\documentclass[9pt,sigconf,nonacm]{acmart}
\usepackage{graphicx} 
\usepackage[english]{babel}
\usepackage{siunitx}
\usepackage{subfigure}
\usepackage{listings}
\usepackage{wrapfig}

\usepackage{multicol}
\usepackage{multirow}
\usepackage{xcolor}
\definecolor{terminalbg}{rgb}{0.95, 0.95, 0.95} 
\definecolor{terminalframe}{rgb}{0.7, 0.7, 0.7} 

\acmYear{2026}
\copyrightyear{2026}
\acmDOI{10.1145/1112233.1112233}
\acmISBN{979-8-4007-xxxx-8/25/09}
\setcopyright{none}
\title{A Multi-Timescale Study of Throughput, Delay, Losses, and Queuing for OneWeb LEO Communications}

\author{Johan Garcia}
\orcid{0000-0003-3461-7079}
\affiliation{
   \institution{Karlstad University}
   \city{Karlstad} 
   \country{Sweden} 
}
\email{johan.garcia@kau.se}

\author{Thomas Dreibholz}
 \orcid{0000-0002-8759-5603}
\affiliation{
   \institution{Simula Metropolitan Centre for Digital Engineering}
   \city{Oslo} 
   \country{Norway} 
}
\email{dreibh@simula.no}

\author{Tarik Čičić}
\orcid{0000-0001-7311-9334}
\affiliation{
   \institution{Simula Metropolitan Centre for Digital Engineering}
   \city{Oslo} 
   \country{Norway} 
}
\email{tarik@simula.no}

\begin{abstract}

LEO communication networks such as Starlink and OneWeb have an unmatched ability to provide global Internet connectivity.
While Starlink has millions of retail customers, OneWeb focuses on commercial and government entities.
To address a gap in current knowledge, this work presents a high-fidelity examination of OneWeb characteristics, covering the four different aspects relevant for network simulation and emulation.  Utilizing high-granularity measurements and a multi-timescale analysis we both confirm previous results, and also identify new system details for both downlink~(DL) and uplink~(UL).
Such details include a DL initial throughput step, the DL 1 ms slot time, a 40~ms rebuffering delay observed at two sites for both DL and UL, a UL resource allocation setup that includes a base-rate allocation of around 1.5 Mbps, and the inference of queuing configuration details. These findings contribute to a better understanding of the complex OneWeb system.

\end{abstract}

\begin{document}

\maketitle

\section{Introduction}
\label{sec:Intro}

In recent years, Low Earth Orbit~(LEO) satellite systems have had a considerable impact in terms of providing global Internet connectivity. Starlink is the largest provider, serving millions of users, and has been the subject of numerous measurement studies
~\cite{garcia2025detailed,ma2023network,tanveer2023making,michel2022first,garcia2023multi,mohan2024multifaceted,kassem2022browser,pan2024measuring,ma2024leo,zhao2026demystifying,kataria2026obstructed,wang2026packet,ullah2025starlink,liu2025vivisecting,laniewski2025measuring,lai2025leocc}. 
Due to the limited access to OneWeb user terminals for the research community, only a limited number of OneWeb active measurement studies are available~\cite{zhao2025measuring, kokkoniemi2024mission, perrin2025measurement,ramirez2025towards}.   

While previous studies on OneWeb have provided some data on throughput and delay aspects, there have so far been limited efforts in performing a detailed characterization aiming to uncover system characteristics and lay the ground for high-fidelity simulation and emulation of OneWeb connectivity for both downlink~(DL) and uplink~(UL).
Such high-fidelity simulation and emulation can be used to evaluate transport layer and application performance over OneWeb connectivity, among other things. 
To perform a high-fidelity simulation there are four aspects that need to be understood, and recreated with appropriate detail in the simulator: the throughput and its evolution over time, the delay and its variation over time, the non-congestion packet loss structure, and the queuing configuration. 

Simulation- and emulation-based evaluation of LEO systems have previously been done for Starlink where emulation or simulation has been used to evaluate congestion control~\cite{mazilu2026experimental,barbosa2023comparative,khan2023realistic,ohs2025phantomlink}. Notably, some such studies have concluded that TCP NewReno/Cubic and TCP BBR have similar performance over Starlink~\cite{barbosa2023comparative,ohs2025phantomlink}, whereas empirical measurement studies~\cite{garcia2025tcp,lai2025leocc} show a large performance difference between these TCP variants over Starlink. Inadequate modeling of partially unknown detailed LEO system behavior can be an important underlying cause for this discrepancy between simulation and empirical findings.

Another area of research that benefits from high-fidelity simulation is development and evaluation of website fingerprinting defenses. 
Such defenses~\cite{pulls2026ephemeral,gong2023wfdefproxy} aim to protect user privacy by mitigating privacy attacks~\cite{shen2023robust,mathews2024laserbeak} that track user website visits based on traffic metadata, including packet timings. The particular packet timing characteristics of LEO systems interplay with fingerprint classification as well as user anonymity set construction, potentially leading to privacy reductions. To examine and counteract this, high-fidelity simulation and emulation of LEO systems are valuable also for this area of research. 

Our OneWeb study is, to our knowledge, the first to perform a detailed investigation of the four modeling aspects for both DL and UL, and provides the following main contributions:

\begin{itemize}
    \item a throughput and delay analysis at multiple time-scales uncovering system characteristics, 
    \item identification of specific artifacts such as the DL initial rate step and the UL base-rate allocation,
    \item a preliminary definition of OneWeb packet loss categories,
    \item a characterization of the queuing configuration including an estimation of the queue size.
\end{itemize}

Our work focuses on the less studied high-granularity end of measurement timing, covering multiple time-scales from hundreds of microseconds up to hundreds of seconds, but leaving the study of Time-of-Day and longitudinal aspects to future work.

\section{Measurement Setup}
\label{sec:Meas}

\begin{figure}
    \centering
    \includegraphics[width=0.6\linewidth]{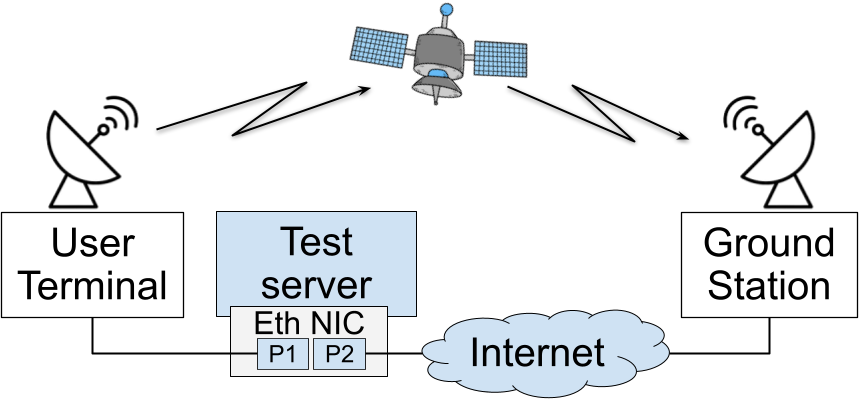}
    \caption{The testbed setup, which measures one-way conditions by sending and receiving with a joint clock.}
    \label{fig:testbed}
\end{figure}

The measurements are performed using an Intellian Technologies OW70L-Dac user terminal (UT) with firmware 1.6.52.1, located on the roof of Oslo Metropolitan University with a free view of the sky. The UT is connected to one port of a dual-SFP28 port Mellanox MT27710 Ethernet NIC on the measurement machine (Intel Xeon Gold 6242 CPU, 96~GiB RAM, Linux kernel 6.17.0-14-generic, Ubuntu~24.04). On the other port on the same NIC, Internet access is provided through a well-provisioned organizational network connecting to Arelion, a major backbone provider as shown in Figure~\ref{fig:testbed}.

The measurement traffic is routed to the OneWeb point-of-presence in Amsterdam, for a traceroute see Appendix~\ref{sec:traceroute}. 
UDP probing traffic is sent simultaneously both in the downlink~(DL) direction, i.e.\ from the Internet to the UT, as well as in the reverse, uplink~(UL), direction.
We utilize the nanoprobe traffic generator~\cite{nanoprobe}, which is capable of capturing NIC hardware~(HW) timestamps both when receiving and, more unusually, when sending packets. In addition, we use tcpdump to record packet captures with software~(SW) timestamps.
With such a setup, the same respective oscillator will be used for both send and receive timestamps, removing the issue of clock drift for both HW and SW timestamps.
To generate the traffic, nanoprobe was configured to use 12~different combinations of packet sizes and inter-probe delays~(IPD), leading to different probing rates, as shown in Table~\ref{tab:ProbeRate}.

\begin{table}[t]
    \centering
    \caption{UDP probing rates (Mbps), as given by the combination of inter-probe delay  and probe packet size.}
    \label{tab:ProbeRate}
    \vspace{-0.8\baselineskip}
    \small
    \sisetup{round-mode=places, round-precision=1}
    \begin{tabular}{l|S S S}
        \toprule
        \multirow{2}{*}{IPD ($\mu$s)} & \multicolumn{3}{c}{Probe packet size (B)} \\
                                      & {150} & {450} & {1500}       \\
        \midrule
        100  & 12.000000 & 36.000000 & 120.000000 \\
        200  & 6.000000  & 18.000000 & 60.000000 \\
        266  & 4.511278  & 13.533835 & 45.112782 \\
        1000 & 1.200000  & 3.600000  & 12.000000 \\
        \bottomrule
    \end{tabular}
\end{table}

Having multiple probing rates is necessary to examine the four different aspects of interest.
We perform two measurement campaigns, the first one having 55~replications of short 10~s runs for each probing rate, spread out over 24~hours. The second campaign consisted of 4~replications of long 200~s runs for each probing rate.
The total measurement duration is 16200~s, or 4.5~hours, composed of $12*55 * 10 = 6600$~s of short runs, and $12*4* 200 = 9600$~s of long runs.  In total, more than 159~million probe packets were measured in February 2026, and then analyzed.

\section{OneWeb Throughput}
\label{sec:Throughput}

\begin{figure}
    \centering
    \subfigure[DL: 200~s view, 1~s bin size]{
        \label{subfig:IMC26_260210_DL_TPUT_Z0}
        \includegraphics[height=2.80cm]{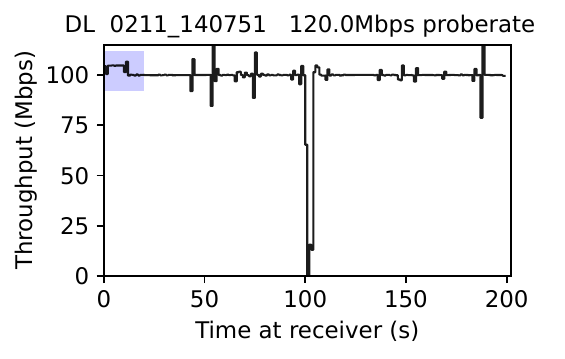}
    }%
    \subfigure[DL: 20~s view, 100~ms bin size]{
        \label{subfig:IMC26_260210_DL_TPUT_Z1}
        \includegraphics[height=2.80cm]{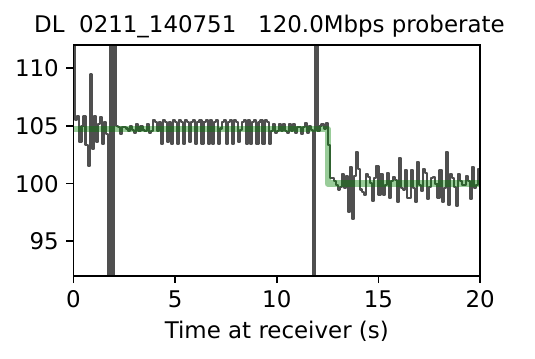}
    }
    \label{fig:2602_DL_TPUT_ALL}
    \subfigure[UL: 200~s view, 1~s bin size]{
        \label{subfig:IMC26_260210_UL_TPUT_Z0}
        \includegraphics[height=2.85cm]{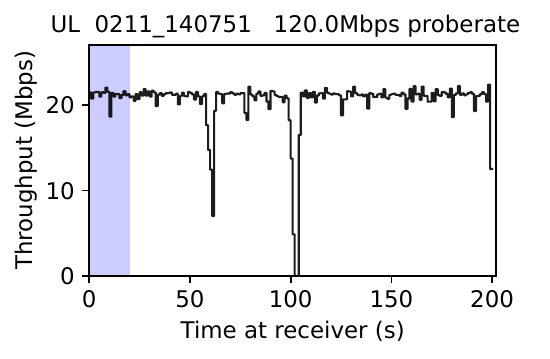}
    }%
    \subfigure[UL: 20~s view, 100~ms bin size]{
        \label{subfig:IMC26_260210_UL_TPUT_Z1}
        \includegraphics[height=2.85cm]{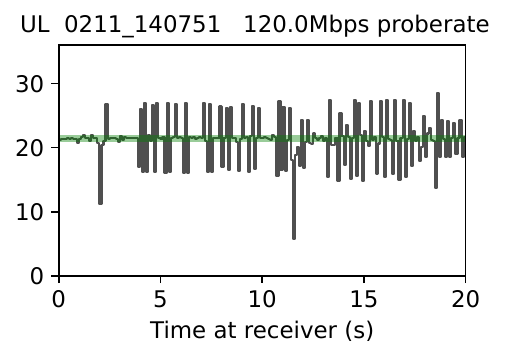}
    }
    \caption{DL and UL throughput at two timescales. The blue-shaded region on the left is shown in the right subfigure. }
    \label{fig:2602_UL_TPUT_ALL}

\end{figure}

A typical OneWeb subscription service level agreement (SLA) is for 100~Mbps DL and 20~Mbps UL, which is also the case here.
Our measurements with above-SLA probe rates show throughput consistent with these subscribed rates. For our 10~s measurements the mean rates were 104.8~Mbps for DL, and 21.4~Mbps for UL. However, a closer study of the throughput characteristics using our 200~s runs reveals several additional interesting details. We first consider the full 200~s view, with throughput computed per 1~s bin, shown in Figures~\ref{subfig:IMC26_260210_DL_TPUT_Z0} and~\ref{subfig:IMC26_260210_UL_TPUT_Z0}.
As our antenna is installed at a fixed location with good visibility, consistent throughput is expected, and is generally observed. However, sporadic throughput reductions can occur. In Figure~\ref{subfig:IMC26_260210_DL_TPUT_Z0} there is a distinct DL throughput drop just after the 100~s mark, and a similar drop is seen also in the concurrent UL measurements in Figure~\ref{subfig:IMC26_260210_UL_TPUT_Z0}. Recall that the nanoprobe measurements were collected simultaneously in both DL and UL directions. In addition to the drop at 100~s, there is also a throughput drop present in the UL measurements close to 60~s, for which there is no corresponding DL drop. Consequently,  there exist different underlying causes for spurious second-timescale throughput reductions in our measurements, some of which impact DL and UL jointly, while others impact only UL throughput.
The full distribution of throughput values is provided in Appendix~\ref{sec:AppendixDistro}.

The initial part of the DL 200~s run contains an interesting artifact, and thus we zoom in on the initial 20~s period. The zoomed-in region is highlighted with a blue shade in Figure~\ref{subfig:IMC26_260210_DL_TPUT_Z0}, and shown in Figure~\ref{subfig:IMC26_260210_DL_TPUT_Z1}. When zoomed-in, the displayed throughput values become slightly more varying as compared to Figure~\ref{subfig:IMC26_260210_DL_TPUT_Z0} due to the smaller time bin used for throughput calculation.
Interestingly, there is a noticeable step-decrease in throughput occurring around 12.5~s. Overlaid in the graph is a green line fitted to an initial throughput of 104.7~Mbps, a step time of 12.5~s, and a subsequent rate of 100.0~Mbps. This step was present also in the other similar runs, two of which are shown in Figure~\ref{subfig:2602_DL_TPUT_Z1_PAIR_APP} of the appendix.

\begin{figure*}
    \centering
    \subfigure[DL 200~s view]{
        \label{subfig:IMC26_260210_DL_OWD_Z0}
        \includegraphics[height=2.9cm]{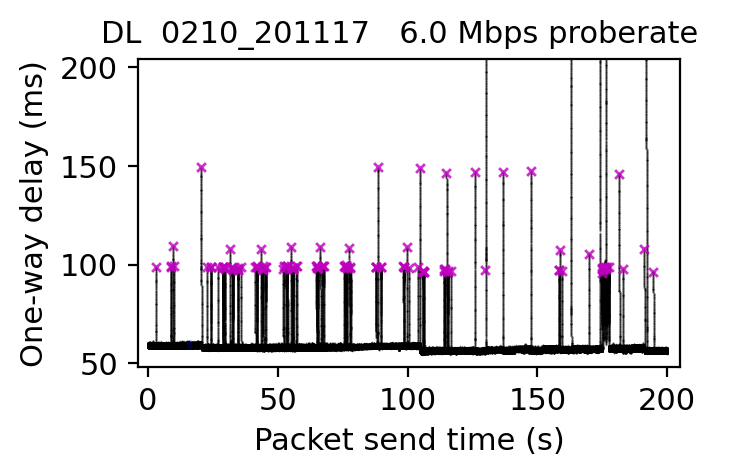}
    }%
    \hfill
    \subfigure[DL 2~s view]{
        \label{subfig:IMC26_260210_DL_OWD_Z1}
        \includegraphics[height=2.9cm]{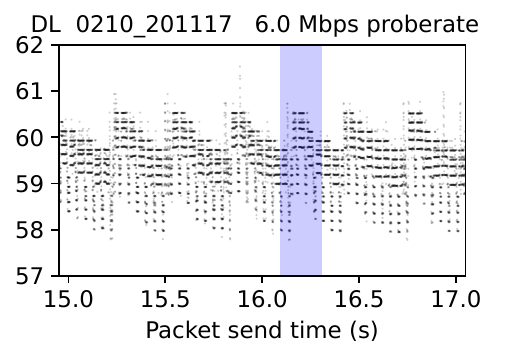}
    }
    \hfill
    \subfigure[DL 200~ms view]{
        \label{subfig:IMC26_260210_DL_OWD_Z2}
        \includegraphics[height=2.9cm]{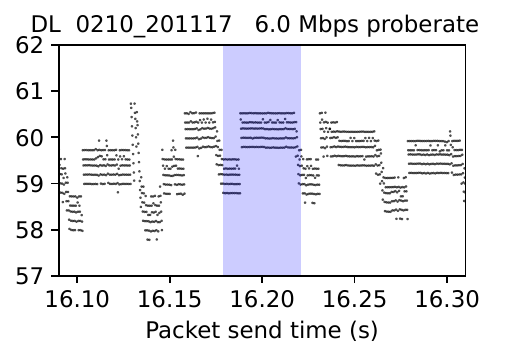}
    }%
    \hfill
    \subfigure[DL 40~ms view]{
        \label{subfig:IMC26_260210_DL_OWD_Z3}
        \includegraphics[height=2.9cm]{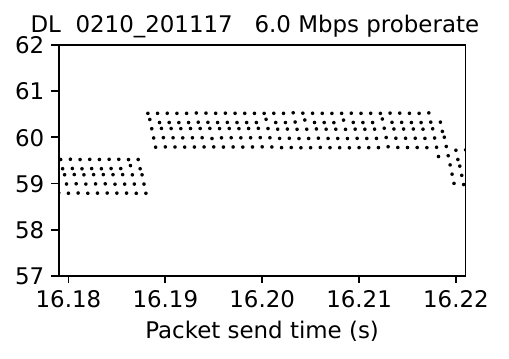}
    }
%
    \subfigure[UL 200~s view]{
        \label{subfig:IMC26_260210_UL_OWD_Z0}
        \includegraphics[height=2.86cm]{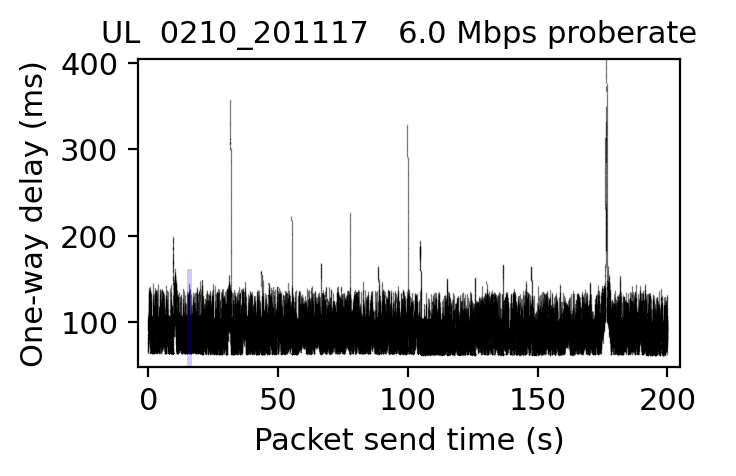}
    }%
    \hfill
    \subfigure[UL 2~s view]{
        \label{subfig:IMC26_260210_UL_OWD_Z1}
        \includegraphics[height=2.86cm]{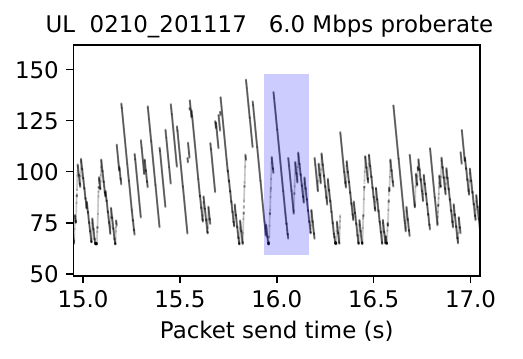}
    }
    \hfill
    \subfigure[UL 200~ms view]{
        \label{subfig:IMC26_260210_UL_OWD_Z2}
        \includegraphics[height=2.86cm]{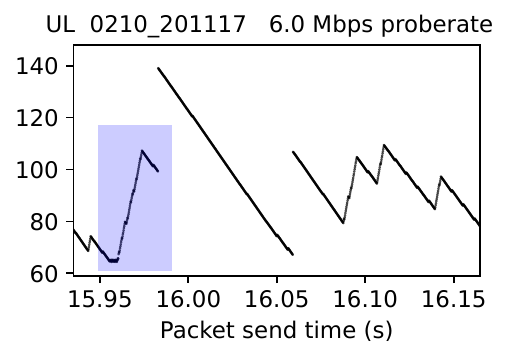}
    }%
    \hfill
    \subfigure[UL 40~ms view, with base rate fitting]{
        \label{subfig:IMC26_260210_UL_OWD_Z3}
        \includegraphics[height=2.86cm]{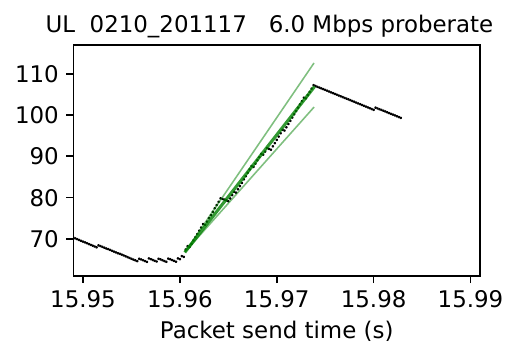}
    }
    \caption{Downlink~(DL, upper row) and Uplink~(UL, lower row) one-way delay at multiple timescales. The difference in resource allocation between DL and UL is evident in the delay-patterns at smaller timescales. Note the difference in y-axis scales.}
    \label{fig:2602_DLUL_OWD_ALL}
\end{figure*}

For the 20~s UL graph shown in Figure~\ref{subfig:IMC26_260210_UL_TPUT_Z1}, no step function is present.
Taking a closer look at the throughput variation patterns seen in the UL 20~s graph in Figure~\ref{subfig:IMC26_260210_UL_TPUT_Z1}, an apparent pattern emerges of one below-average 100~ms bin followed by a corresponding above-average bin. This pattern reflects a buffer-and-release cycle, resulting from in-network packet buffering and a subsequent burst release, occurring at timescales sufficiently prolonged to manifest at this 100~ms bin size. The buffering is intertwined with the physical and link-layer resource allocation strategy, 
and the difference in relative magnitude of the buffer-and-release cycles between UL and DL points towards differences in resource allocation details between UL and DL directions. The next section on delay
provides more details on the buffer-release cycle and its impact on delay.

\section{OneWeb One-way Delay}
\label{sec:OWD}

We now move from throughput to delay. In order to examine the characteristics of the one-way delay~(OWD), we utilize lower-rate probing traffic to exclude the queuing delay component from the OWD.
To obtain a global average OWD one can utilize all runs with a probing rate $<$ 100~Mbps for DL, and $<$ 20~Mbps for UL. Then, the 66~million DL probing packets had a mean of 59~ms and a median of 58~ms, while UL had a mean of 103~ms and median of 93~ms.
These values match well with other reported DL/UL medians of 57~ms and 89~ms~\cite{ramirez2025towards}. 
A full distribution plot is provided in Appendix~\ref{sec:AppendixDistro}.

However, such aggregated delay statistics do not convey all  structural details. For a more detailed OWD examination we first focus on a probing configuration of 200~$\mu$s inter-probe delay and 150~byte probe packets, which gives a probing rate of 6~Mbps.
Figure~\ref{fig:2602_DLUL_OWD_ALL}  provides an overview of the resulting OWD characteristics for DL and UL at multiple timescales. 
We initially consider the full 200~s DL run as shown in Figure~\ref{subfig:IMC26_260210_DL_OWD_Z0}, and here it can be noted that there are numerous delay spikes present.
Such OWD delay spikes have been observed also for Starlink~\cite{garcia2025detailed}, but there they are typically more infrequent and associated with the 15~s periodic reconfiguration of resources.
A notable aspect of the OneWeb OWD delay spikes is that they extend to a few typical values, whereas for Starlink the magnitude of the spikes varies considerably between individual spikes. The peak OWD values in these spikes, 
marked with purple x's in Figure~\ref{subfig:IMC26_260210_DL_OWD_Z0},
will be discussed later. 
We now instead consider the absolute majority of all DL OWD measurements, which reside in a narrow OWD interval.  
For our UT and measurement server location, this interval is between 55~and 62~ms.  By plotting all observations with a restricted range on the y-axis, we can note the specifics of the OWD evolution as shown in Figure~\ref{subfig:IMC26_260210_DL_OWD_Z1}.
It is clear that there is a specific structure present at this finer time-scale, a repetitive block structure with block lengths of 300-400~ms. 
When further zooming in to a 200~ms range on the x-axis in Figure~\ref{subfig:IMC26_260210_DL_OWD_Z2}, it can be seen that the blocks are composed of an alternating pattern of slightly higher and slightly lower OWD sections within the blocks.
The relative lengths between these sections varies between runs, likely due to variation in resource allocation. 

At a zoom in to a 40~ms range as seen in Figure~\ref{subfig:IMC26_260210_DL_OWD_Z3}, the individual probe packets  can now easily be visually discerned by each black dot.  Here, consecutive probing packets form a downward sloping pattern, typically consisting of five consecutive packets, before jumping up one millisecond.
A similar  downward sloping visual appearance has been observed for Starlink~\cite{garcia2025detailed}. 
This downward-sloping behavior appears when there is time slotting along the end-to-end path resulting in a small-timescale buffer and release pattern. The packets in a slot are received as a burst from the UT when the physical layer slot has been decoded.
While for Starlink the buffering duration is a multiple of the Starlink frame time of 1.33~ms, here we can observe such slotting behavior with a duration of 1~ms.  This is a strong indication that OneWeb uses a 1~ms link-layer slot time in the downlink direction. Concurrent work from the positioning domain has employed blind signal identification of the OneWeb physical layer, reporting that OneWeb uses a 1~ms slot-time~\cite{komodromos2026signal} and a 10~ms frame time, supporting our network-layer observation of the 1~ms slot-time.

For the UL 200~s run seen in Figure~\ref{subfig:IMC26_260210_UL_OWD_Z0},  there is a marked difference compared to DL in that the variation in baseline OWD covers a much wider range. For DL, the variation is around 55 to 62~ms, while for UL it is around 60 to 125~ms.
When looking at the smaller 2~s timescale in Figure~\ref{subfig:IMC26_260210_UL_OWD_Z1}, there are not the same repetitive structures as for DL. Instead, there is a structure of upwards and downwards slopes with some step increases in OWD. The decreasing OWD seen in the downwards slope occurs when buffered packets are received with much smaller inter-packet distance than they were sent with. 
An alternate view on this data is provided in Appendix~\ref{sec:AppendixSvsR}.

\begin{figure}[t]
    \centering
    \subfigure[Distribution of fitted base rates]{
        \label{subfig:IMC_26_UL_ratefit_full}
        \includegraphics[height=2.99cm]{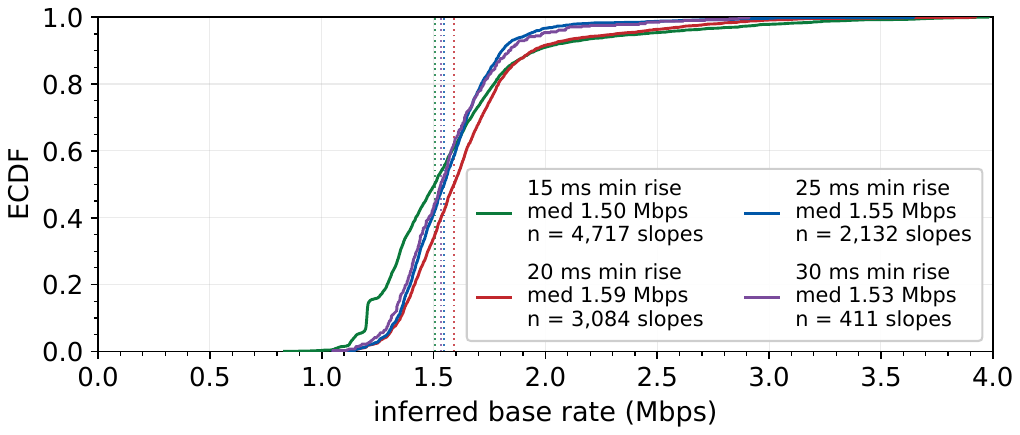}
    }%
    \\
    \subfigure[Distribution of UL OWD at different probe rates]{
        \label{subfig:IMC26_UL_OWD_CDF}
        \includegraphics[height=2.89cm]{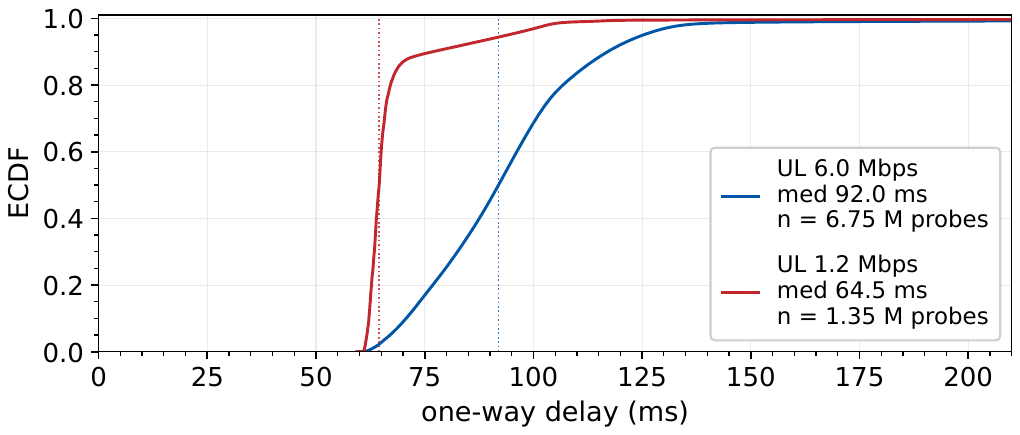}
    }
    \caption{Distribution of inferred UL baserate for different minimum OWD increase of the upwards slope (see Fig 3(h)), and distribution of UL one-way delay for probe traffic above and below the base-rate. }
    \label{fig:UL_basrateCDFs}
\end{figure}

In both Figure~\ref{subfig:IMC26_260210_UL_OWD_Z2} and~\ref{subfig:IMC26_260210_UL_OWD_Z3}, one can observe upward sloping OWD streaks. 
At the 40~ms plot in Figure~\ref{subfig:IMC26_260210_UL_OWD_Z3} this is most clearly seen, and we have in that graph additionally added a fitted green OWD  slope.
We know the probing rate, $r_p$, which is 6~Mbps, the start time, $t_s$, end time, $t_e$, and the start OWD, $d_s$, of the slope to fit. We can search for the drain rate, $r_d$, that produces the best fitting end OWD, $d_e$, given the empirical observations $d_i$, i.e.\
\[
\hat r_d
=
\arg\min_{0<r_d\le r_p}
\sum_{i:\, t_s \le t_i \le t_e}
\left(
d_i
-
\left[
d_s
+
\frac{d_e(r_d)-d_s}{t_e-t_s}(t_i-t_s)
\right]
\right)^2,
\]
where
$d_e(r_d)=d_s+(t_e-t_s)\left({r_p}/{r_d}-1\right)$.
The manually fitted slope in the graph has $r_d=1.5$~Mbps, with the two thinner slope lines indicating 1.5$\pm 10\%$~Mbps for parameter sensitivity illustration.  Interestingly, all empirical upward slopes seem to have the same slope coefficient, thus indicating that $r_d$ is a system-defined, fixed rate. We next search all such upward slopes in our data set, applying different minimum OWD increases to qualify the slope for base-rate fitting. The resulting CDFs of the inferred rates are shown in Figure~\ref{subfig:IMC_26_UL_ratefit_full}. 
The uplink OWD distributions when the probing rate is above or below the base rate are shown in Figure~\ref{subfig:IMC26_UL_OWD_CDF}.
As can be seen, for the lower 1.2 Mbps probing rate, the variation in OWD between the 0th and 80th percentiles is less than 10 ms. For the higher 6 Mbps probing rate, the corresponding variation approaches 50 ms. The much larger OWD variation is hypothesized to come from the dynamic resource allocation that is performed when the base-rate allocation is saturated. Thus, the below-base-rate sending rate subjects the probing packets to much lower variability in the one-way delay, implying that below-base-rate packets are typically scheduled for immediate transmission in the uplink. 

\begin{figure}[tb]
    \centering
    \subfigure[UL 200~s view]{
        \label{subfig:IMC26_260210_UL_OWD_Z0-1_12}
        \includegraphics[height=2.89cm]{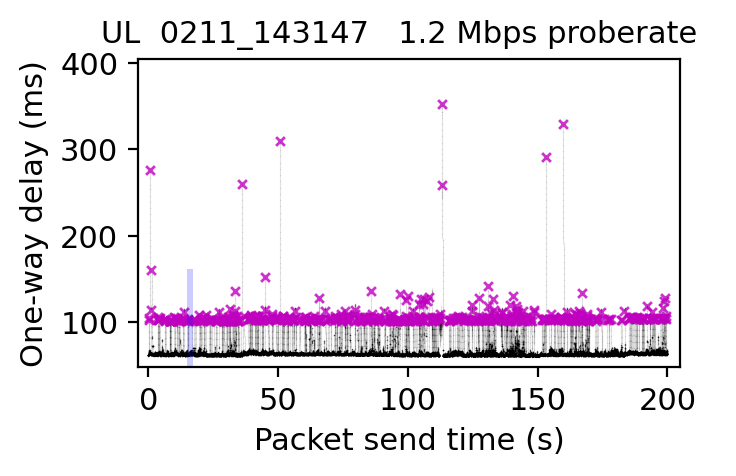}
    }%
    \subfigure[UL 2~s view]{
        \label{subfig:IMC26_260210_UL_OWD_Z1-1_12}
        \includegraphics[height=2.89cm]{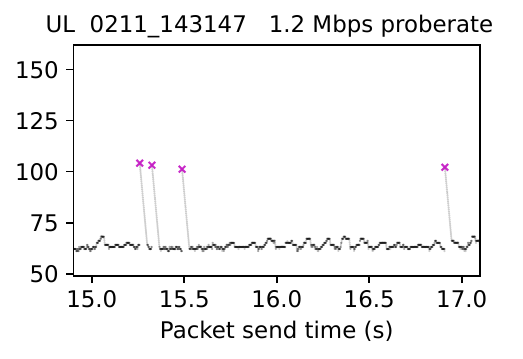}
    }
    \caption{UL OWD for a probing rate of 1.2~Mbps, i.e. below the base-rate. Note distinct difference to the 6.0 Mbps probing rate, i.e. above the base-rate, shown in Fig 3(e,f).}
    \label{fig:2602_UL_OWD12_ALL}
\end{figure}

To illustrate further, an example time-series with a 1.2~Mbps probing rate is shown in Figure~\ref{fig:2602_UL_OWD12_ALL}.
For this lower probing rate the vast majority of observations have an OWD within a few milliseconds around 65~ms.  In contrast, the 6~Mbps probing rate runs shown in Figures~\ref{subfig:IMC26_260210_UL_OWD_Z0} and~\ref{subfig:IMC26_260210_UL_OWD_Z1} showed very large OWD variability.
This difference in visual appearance again suggests that the OneWeb UL has some transmission capacity allocated as a base-rate, while further capacity is more dynamically allocated, as has been discussed for other satellite systems in~\cite{li2026dynamic,miao2022research}.

\begin{figure}[htb]
    \centering
    \subfigure[Downlink]{
        \label{subfig:IMC26_2602_DL_OWDHIST}
        \includegraphics[width=0.47\columnwidth]{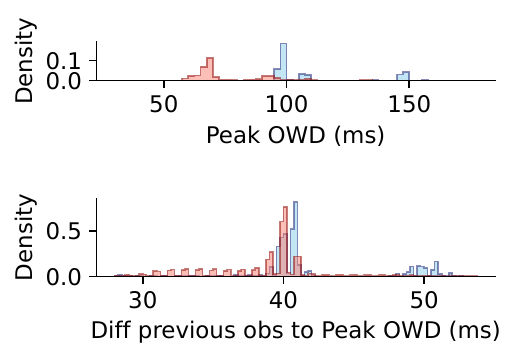}
    }%
    \hfill
    \subfigure[Uplink]{
        \label{subfig:IMC26_2602_UL_OWDHIST}
        \includegraphics[width=0.47\columnwidth]{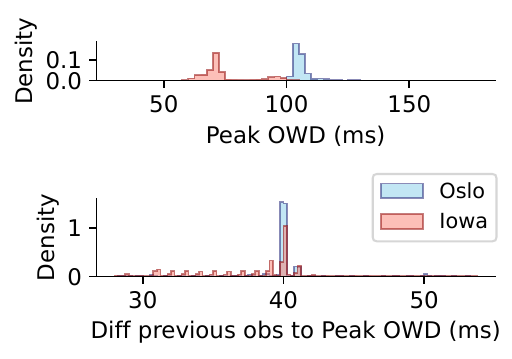}
    }
    \caption{Peak-OWD (i.e.\ purple x of Figs 3(a),5(a,b)), and difference between peak OWD and previous observation. While peak OWD values change with location, difference is similar.}
    \label{fig:2602__OWDDISTR_ALL}
\end{figure}

\begin{figure*}[htbp]
    \centering
    \subfigure[Spurious loss]{
        \label{fig:IMC26_LOSS_1}
        \includegraphics[height=2.60cm]{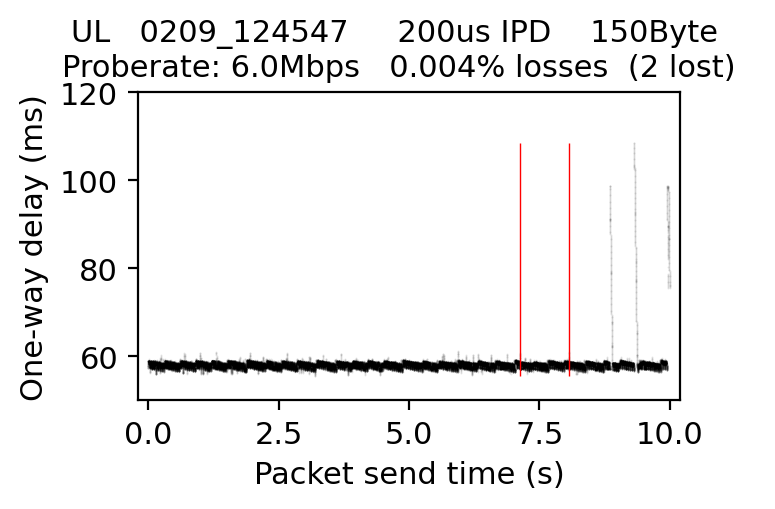}
    }%
    \hfill
    \subfigure[Delay-coupled loss]{
        \label{fig:IMC26_LOSS_2}
        \includegraphics[height=2.60cm]{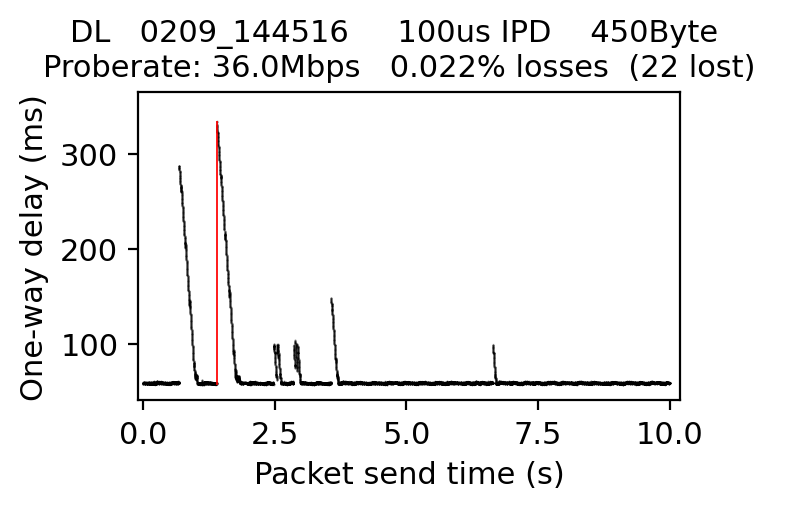}
    }
    \hfill
    \subfigure[Outage loss]{
        \label{fig:IMC26_LOSS_3}
        \includegraphics[height=2.60cm]{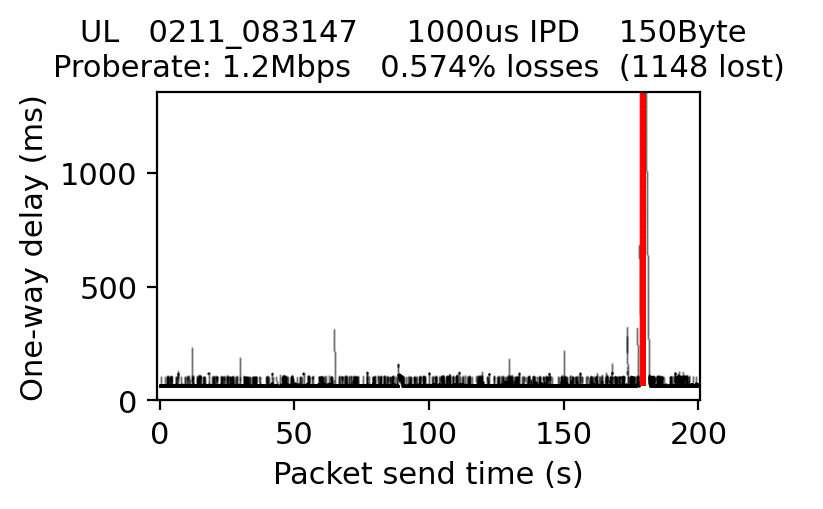}
    }%
    \hfill
    \subfigure[Under-capacity loss]{
        \label{fig:IMC26_LOSS_4}
        \includegraphics[height=2.60cm]{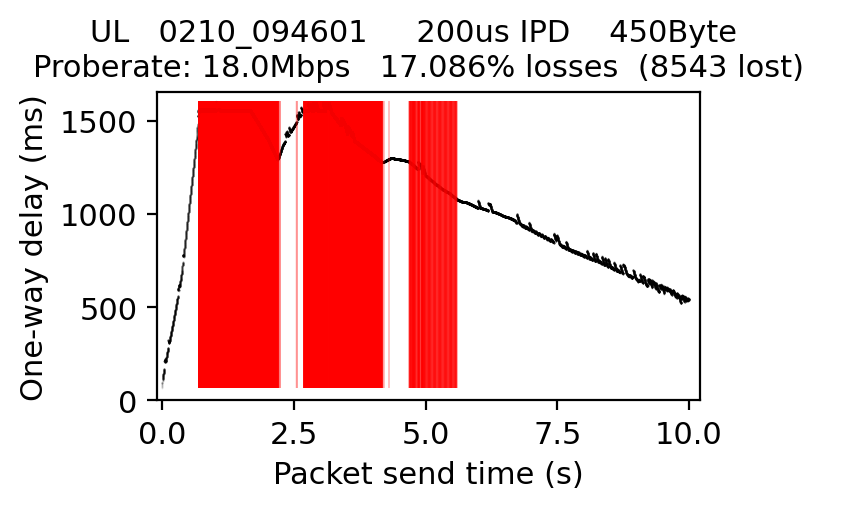}
    }
    \caption{Examples of the four OneWeb loss categories, losses marked with red vertical lines.} 
    \label{fig:2602_LOSS_ALL}
\end{figure*}

Returning to the OWD peaks, i.e.\ the purple crosses seen in Figures~\ref{subfig:IMC26_260210_DL_OWD_Z0},~\ref{subfig:IMC26_260210_UL_OWD_Z0-1_12}, and~\ref{subfig:IMC26_260210_UL_OWD_Z1-1_12}, the distributions of these peak values are provided in the upper graph of Figure~\ref{fig:2602__OWDDISTR_ALL}. Below is the distribution of the difference between a peak and the OWD of the preceding packet. To complement our measurements, we for this analysis also utilize data from a 2025 measurement campaign done in Iowa, US.  We extract DL and UL OWDs from the May 2025 IRTT data~\cite{zhao_2025_15786387}, obtaining 40~million values.
As the Iowa setup used 100~times coarser inter-packet timings, much of our analysis is inapplicable, but a peak analysis can be performed.
Due to differences in ground-station placement and terrestrial routing the baseline and peak delays vary between the two locations. At Oslo peaks are around 100~ms and at Iowa around 70 ms.  Interestingly, both locations have similar difference between a peak OWD and the preceding packet, at around 40~ms, a value consistent with 4x of the 10~ms frame time~\cite{komodromos2026signal}.
While the exact causes of this observed behavior cannot be determined with certainty, we name this phenomenon as the ``40~ms rebuffer delay''. 
Our two-site data suggest that this 40~ms rebuffer delay could be a global system characteristic.
A speculative, but plausible, underlying mechanism is that 
this delay masks retransmissions that
are occurring over the satellite segment, and that the system is configured to produce a  single static delay value for these events. Such retransmissions would be consistent with the very low loss rates we observed, as discussed next.
Establishing that this rebuffer delay has a fixed value is useful when considering how to design adaptation or compensation strategies for applications that may be sensitive to such delay spikes.

\section{OneWeb Packet Loss}
\label{sec:PktLoss}

In our measurements of OneWeb non-congestion related packet loss we use the same below-capacity subset as for the OWD analysis.
We find that loss is an extremely rare occurrence in our data, with the vast majority of measurement runs having zero packet losses. Based on the cases when losses do occur, we can create four separate loss categories which are illustrated in Figure~\ref{fig:2602_LOSS_ALL}. Spurious losses are losses of a single packet or a few packets occurring seemingly randomly. Delay-coupled losses are single or few-packet losses occurring in conjunction with an increased OWD.
Thirdly, outage losses are when losses occur for a longer duration of more than half a second. 
For UL we also observe a fourth loss type, under-capacity losses, which occur when the capacity that OneWeb can instantaneously provide is below the probing rate used. This causes the queue to fill, increasing the OWD, until the queue overflows and packets are lost. As our probing traffic is inelastic and does not react to these limited-capacity losses, persistent losses consequently occur. For congestion-controlled traffic using TCP, QUIC, etc., the sender would instead adapt the sending rate when the first limited-capacity losses are detected leading to lower losses than seen in Figure~\ref{fig:IMC26_LOSS_4}.

For DL, there were a total of 14850~s of below-capacity measurement runs. During this time, there were 3~longer outage loss events of 0.5+~seconds, 8~multi-packet and 16~single-packet occurrences of delay-coupled or random loss.
For UL, the lower capacity resulted in 10800~s of below-capacity runs. There were 5~outage loss events and 5~multi-packet occurrences of delay-coupled or random loss. In addition, there were 4~multi-second under-capacity loss events.
We use the term under-capacity losses rather than congestion-induced losses to indicate that the loss occurs because the system is unable to provide some expected capacity, rather than the sender sending more than some available capacity. Here, the expected capacity would be the 20 Mbps SLA rate, and the losses shown in Figure~\ref{fig:IMC26_LOSS_4} are occurring at an 18 Mbps probing rate.

Overall, for DL there were on average less than one outage event and a couple of single or multi-packet loss events per hour, and for UL it was similar. For many application scenarios, this level of connection quality in terms of packet loss would be sufficient. 
With the exception of under-capacity losses, our analysis finds no systematic relationship between either inter-probe delay, packet length, or probing rate,  and the resulting loss rate. 
Overall, it appears that the physical and link layer mechanisms implemented in OneWeb to handle challenging physical conditions and suppress losses are working successfully for the absolute majority of time for our measurements. 
However,  these mechanisms are likely also coupled to the considerable delay variations discussed in the previous section.
We note that the attribution of the likely cause of some of these rare losses is challenging. Some losses could possibly be unrelated to OneWeb, occurring somewhere else along the end-to-end path. 
Notwithstanding, we consider this loss categorization useful for future OneWeb studies.

\section{OneWeb Queuing Characteristics}
\label{sec:Q}

\begin{figure}[t]
    \centering
    \subfigure[DL 30~s view]{
        \label{fig:IMC26_260210_DL_Q_Z0}
        \includegraphics[height=2.8cm]{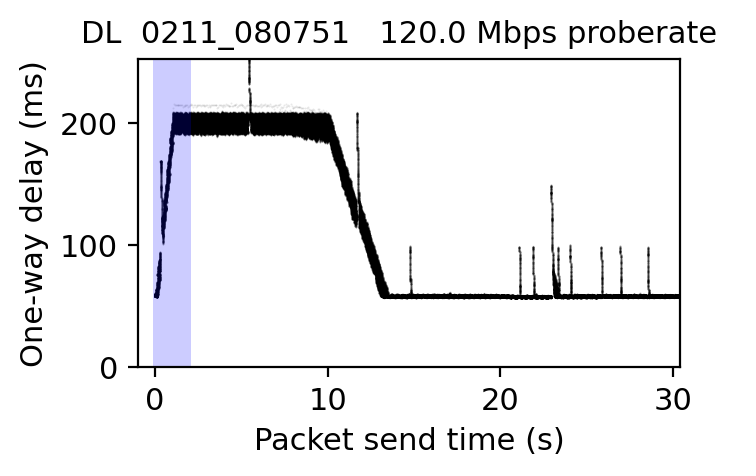}
    }%
    \subfigure[DL 2~s view]{
        \label{fig:IMC26_260210_DL_Q_Z1}
        \includegraphics[height=2.8cm]{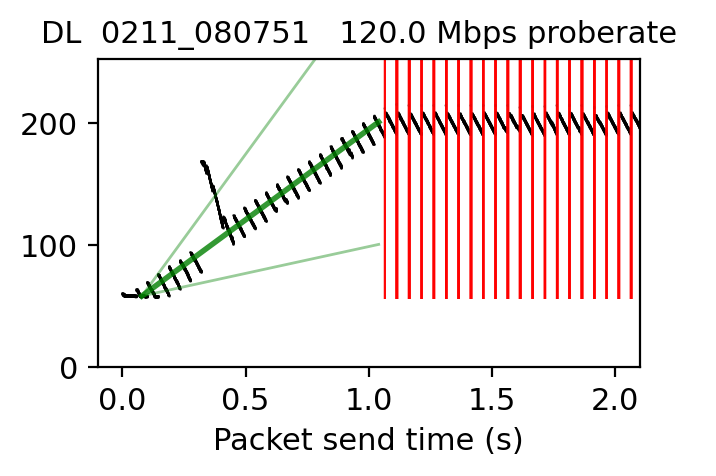}
    }
    \subfigure[UL 30~s view]{
        \label{fig:IMC26_260210_UL_Q_Z0}
        \includegraphics[height=2.8cm]{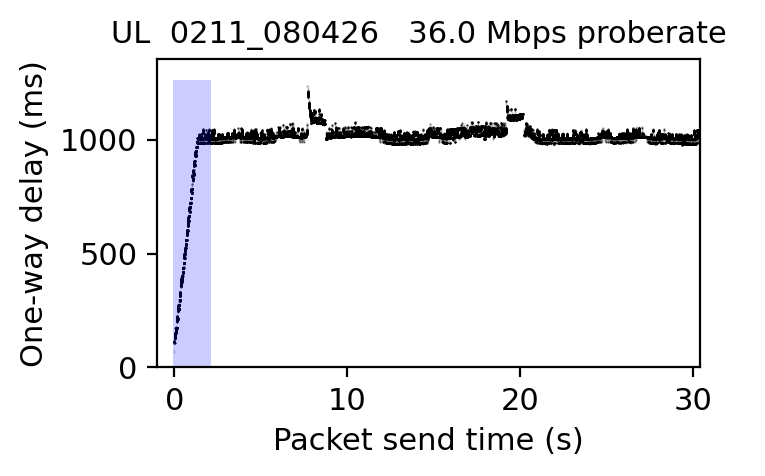}
    }%
    \subfigure[UL 2~s view]{
        \label{fig:IMC26_260210_UL_Q_Z1}
        \includegraphics[height=2.8cm]{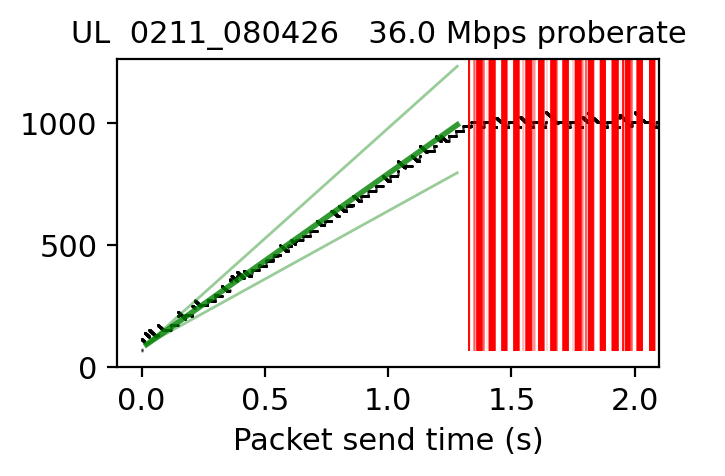}
    }
    \caption{DL and UL queuing dynamics,  losses marked with red vertical lines.  Initial 2 s behavior is consistent with drop-tail buffer management.}
    \label{fig:2602_DL_Q_ALL}
\end{figure}

To examine queuing characteristics we use the same above-capacity runs as for throughput characterization.
However, the focus is now on the delay-loss interplay as
shown in Figure~\ref{fig:2602_DL_Q_ALL}. In the first subfigure, \ref{fig:IMC26_260210_DL_Q_Z0}, the losses are not marked as the aim is to provide an overview impression of the evolution of the OWD when the probing rate is above the capacity. 
It turns out that the evolution of the OWD under load is somewhat unexpected. As the queue fills up the delay increases to a plateau at 200~ms. This higher delay is, however, only present for the first 10~s, and then the OWD is reduced to be approximately the same as the baseline OWD.
So, also from a queuing perspective we find clear evidence of two distinct phases in the behavior of the downlink, one during the first 10~to 13~s, and then another behavior after that.

To infer the details of the queue characteristics we in Figure~\ref{fig:IMC26_260210_DL_Q_Z1} now focus on the initial seconds of the transfer, as this is where queue build-up is occurring. Of particular interest is the region until the queue is full, and the first loss due to queue overflow occurs.
As we know that the probing rate, $r_p$, is fixed at 120~Mbps, we can solve for the drain rate similarly to what was done in Section~\ref{sec:OWD}. 
A fitted line is shown as the thicker green line in the subgraphs, and an $r_d$ value of 105~Mbps provides a very good fit whereas the alternate fits at 105$\pm$5~Mbps, shown with thinner lines,  clearly do not match the empirical observations.
We now know the probe rate $r_p$ and the drain rate $r_d$, and can easily retrieve the time of the first packet loss $t_l$. Thus,  we can compute the queue capacity $q_b$, in bytes, as $q_b = (r_p-r_d) / 8 * t_l$. The queue size in packets~$q_p$ can be computed by dividing this by the probe packet size. Performing this calculation for the DL gives a median and 95\% confidence interval (CI)  of 1.92$\pm$0.2~MiB and a~$q_p$ of around 1341 packets.

For UL, Figure~\ref{fig:IMC26_260210_UL_Q_Z0} shows that the delay when the queue is full goes up to a typical value of 1000~ms. This is considerably higher than the case for the DL queue. 
Figure~\ref{fig:IMC26_260210_UL_Q_Z1} includes a fitted slope to estimate the drain rate. The probing rate used for these runs is 36~Mbps, and the best fit for the drain rate is obtained at 21~Mbps.
Similar as for the DL, we perform a calculation of the queue size. For the 36~Mbps probing rate which uses 450~byte packets the result is a $q_b$ of 2.31$\pm$0.01~MiB and a $q_p$ of around 5387~packets. However, if we examine the 45.1~Mbps probing rate, which uses 1500~byte packets, then $q_b$ is around 2.44$\pm$0.01~MiB but $q_p$ is around 1705 packets.
Based on these queue size calculations done for different probe packet sizes, we can conclude that the UL queue is not dimensioned according to a set packet limit. If that would have been the case there could not be the large variation in computed $q_p$ between the two probe packet sizes.  However, we can not categorically state that the queue sizing is done in bytes, as there is also the possibility that drops are controlled according to some delay threshold, or some other opaque AQM or proxy mechanism. 
We leave a deeper investigation of this to future research.

\section{Related Work and Discussion}
\label{sec:Discussion}

Four active measurement studies of OneWeb could be located at the time of writing~\cite{kokkoniemi2024mission,perrin2025measurement,zhao2025measuring,ramirez2025towards}. 
Like our study, most related work reflects the conditions for a single region and UT combination. 
In contrast to earlier OneWeb studies, our multi-rate and sub-millisecond probing design allows us to infer novel insights on UL base-rate allocation, loss characteristics, and queue sizing, while also providing more generic throughput and delay results which can be related to previous works.
An early study measuring from a UT in Finland 2022-2023~\cite{kokkoniemi2024mission} focused on LEO use for public safety organizations. Several different applications and their QoS requirements are considered. Baseline metrics such as delay and throughput are measured. In general there is reasonable agreement with our results, although we observe higher throughput likely because they had a lower 75/15~Mbps rate provisioning and the OneWeb constellation not being fully operational at the time. 

OneWeb characteristics have also been examined in a study focusing on liquid data transport~\cite{perrin2025measurement}, measuring from Iowa in the US. 
In~\cite{perrin2025measurement}, RTT values were measured with ping and throughput with iperf3, with delay values lower than our measurements, 
likely due to differences in terrestrial routing. Reported throughput is similar, with UDP measurements typically arriving at the 100~Mbps DL SLA target, although UL frequently misses the 20~Mbps SLA target.

OneWeb performance is examined in~\cite{ramirez2025towards} as part of a broader study on reliable connectivity when using multiple connectivity options such as 5G, Starlink, and OneWeb. The focus is on performance during mobility, with antennas mounted on cars driving around Copenhagen. 
Due to the challenging conditions, OneWeb is frequently unable to obtain the target bit rate of 5~Mbps, but the one-way delay results  are very similar to ours at the median.

A comprehensive measurement study of OneWeb is performed in~\cite{zhao2025measuring}. The study performs measurements mainly from the same UT located in Iowa as~\cite{perrin2025measurement}, but performs a more complete analysis looking into throughput, latency, and the impact of handover events. It also compares the throughput performance of different TCP versions, observing no major differences
between TCP BBR and TCP Cubic.
This differs from the case of Starlink, where those congestion controls behave very differently~\cite{garcia2025tcp,lai2025leocc}.
In addition, \cite{raman2023dissecting} analyzes M-Lab and RIPE data involving 18~satellite operators, including OneWeb. 
In terms of limitations, we note the results presented here reflect the conditions of a single user terminal with a specific firmware, at a single location, using a single point-of-presence, and with data collected during for a limited time.

\section{Conclusions}

We have studied the characteristics of OneWeb from the aspects of throughput and delay over multiple timescales, loss categories,
and queuing configuration.  Several novel findings are reported such as 1)~an initially higher downlink throughput during the first 12.5~s with an associated queuing adaptation, 2)~the existence of two different uplink resource-allocation modes, where traffic fitting in under the base-allocated transmission rate of approximately 1.5~Mbps will have up to 5x less delay variation than traffic above that rate, 3)~the DL and UL queues are holding approximately 2 to 2.5~MiB, and the UL queue is not sized in terms of packets, 4)~the identification of a 40~ms rebuffering delay observed at multiple sites.
This work contributes to better system understanding, 
provides crucial input toward the construction of networking-oriented OneWeb simulators and emulators, and opens up multiple avenues for future research including multi-vantage-point and longitudinal studies.

\section*{Acknowledgments}

This research was partly funded by the Swedish Knowledge Foundation and Karlstad Internet Privacy
Lab~(KIPL).

\bibliographystyle{ACM-Reference-Format}
\bibliography{2603-KIPL-OneWeb}

@article{mathews2024laserbeak,
  title={Laserbeak: Evolving website fingerprinting attacks with attention and multi-channel feature representation},
  author={Mathews, Nate and Holland, James K and Hopper, Nicholas and Wright, Matthew},
  journal={IEEE Transactions on Information Forensics and Security},
  volume={19},
  pages={9285--9300},
  year={2024},
  publisher={IEEE}
}

@inproceedings{shen2023robust,
author = {Meng Shen and Kexin Ji and Zhenbo Gao and Qi Li and Liehuang Zhu and Ke Xu},
title = {Subverting Website Fingerprinting Defenses with Robust Traffic Representation},
booktitle = {Proc. USENIX Security},
year = {2023},
}

@article{pulls2026ephemeral,
  title={Ephemeral Network-Layer Fingerprinting Defenses},
  author={Pulls, Tobias and Korhonen, Topi and Witwer, Ethan and Carlsson, Niklas},
  journal={Proceedings on Privacy Enhancing Technologies},
  year={2026}
}

@article{gong2023wfdefproxy,
  title={Wfdefproxy: Real world implementation and evaluation of website fingerprinting defenses},
  author={Gong, Jiajun and Zhang, Wuqi and Zhang, Charles and Wang, Tao},
  journal={IEEE Transactions on Information Forensics and Security},
  volume={19},
  pages={1357--1371},
  year={2023},
  publisher={IEEE}
}

@inproceedings{mazilu2026experimental,
  title={An Experimental Study of Congestion Control in LEO Satellite Networks},
  author={Mazilu, Mihai and Valentine, Aiden and Wakeman, Ian and Parisis, George},
  booktitle={2026 IFIP Networking Conference (IFIP Networking)},
  pages={1--9},
  year={2026},
  organization={IEEE}
}

@Dataset{ zhao_2025_15786387,
	author = "Jinwei Zhao and Jianping Pan",
	title = "{LENS (OneWeb) - 202505}",
	month = jul,
	year = "2025",
	publisher = "Zenodo",
	url = "https://doi.org/10.5281/zenodo.15786387",
	version = "2025-05",
	xdoi = "10.5281/zenodo.15786387"
}

@Article{ li2026dynamic,
	author = "Zhen Li and Zhigang Yu and Yang Zhang and Guo Li and Tao Guo",
	title = "{Dynamic Resource Sharing for Satellite Uplink via Online Convex Optimization}",
	journal = "{IEEE Transactions on Networking}",
	volume = "34",
	pages = "4185--4199",
	numpages = "15",
	year = "2026",
	issn = "2998-4157",
	xdoi = "10.1109/TON.2026.3672564"
}

@Article{ miao2022research,
	author = "Zhongyu Miao and Te Chen and Xuan Feng and Xiaogeng Hou and Zhong Zheng and Ying Tao and Ying Wang",
	title = "{Research on Resource Allocation Algorithm for Satellite Uplink to Provide Differentiated QoS Support}",
	journal = "{IEEE Systems Journal}",
	volume = "17",
	number = "1",
	pages = "1146--1157",
	numpages = "12",
	month = mar,
	year = "2023",
	issn = "1937-9234",
	xdoi = "10.1109/JSYST.2022.3179170"
}

@Misc{ nanoprobe,
	author = "Simon Sundberg",
	title = "{Nanoprobe: {UDP} Packet Generator with Hardware Timestamp Support Based on Nanoping}",
	howpublished = "\url{https://github.com/simosund/nanoprobe}",
	journal = "{GitHub Repository}",
	year = "2026",
	publisher = "GitHub"
}

@InProceedings{ kataria2026obstructed,
	author = "Bhaskar Kataria and Hammas Bin Tanveer and Rishab Nithyanand and Rachee Singh",
	title = "{What Obstructed Skies Teach Us About Satellite Internet}",
	booktitle = "{NINeS}",
	year = "2026",
	publisher = "Dagstuhl Publishing",
	xdoi = "10.4230/OASIcs.NINeS.2026.7"
}

@Article{ wang2026packet,
	author = "Tingting Wang and Tengfei Liu and Ye Li and Jinwei Zhao and Ruifeng Gao and Sheng Wu and Jianping Pan",
	title = "{Packet Loss Modeling and Forward Erasure Correction for LEO Satellite Networks}",
	journal = "{IEEE Transactions on Communications}",
	volume = "74",
	pages = "3999--4013",
	numpages = "15",
	year = "2026",
	publisher = "IEEE",
	issn = "1558-0857",
	xdoi = "10.1109/TCOMM.2026.3658383"
}

@Article{ zhao2026demystifying,
	author = "Jinwei Zhao and Jack Baude and Ali Ahangarpour and Vaibhava Krishna Devulapalli and Sree Ganesh Lalitaditya Divakarla and Zhi-Li Zhang and Jianping Pan",
	title = "{Demystifying Starlink Network Performance under Vehicular Mobility with Dynamic Beam Switching}",
	journal = "{arXiv Preprint arXiv:2601.13790}",
	year = "2026",
	xdoi = "10.48550/arXiv:2601.13790"
}

@Article{ liu2025vivisecting,
	author = "Zikun Liu and Fan-Xue Gabriella Reidys and Sarah Tanveer and Deepak Vasisht",
	title = "{Vivisecting Starlink Throughput: Measurement and Prediction}",
	journal = "{Proceedings of the ACM on Networking}",
	volume = "3",
	number = "CoNEXT4",
	numpages = "23",
	month = nov,
	year = "2025",
	publisher = "Association for Computing Machinery",
	address = "New York, NY, USA",
	url = "https://doi.org/10.1145/3768971",
	articleno = "24",
	issue_date = "December 2025",
	xdoi = "10.1145/3768971"
}

@InProceedings{ zhao2025measuring,
	author = "Jinwei Zhao and Owen Perrin and Ali Ahangarpour and Jianping Pan",
	title = "{Measuring the OneWeb Satellite Network}",
	booktitle = "{2025 9th Network Traffic Measurement and Analysis Conference~(TMA)}",
	pages = "1--10",
	numpages = "10",
	year = "2025",
	publisher = "IEEE",
	xdoi = "10.23919/TMA66427.2025.11096999"
}

@InProceedings{ perrin2025measurement,
	author = "Owen Perrin and Evan Gossling and Daji Qiao and Hongwei Zhang",
	title = "{A Measurement Study of Dynamics and Liquid Data Transport in OneWeb LEO Satellite Networks}",
	booktitle = "{MILCOM 2025 - 2025 IEEE Military Communications Conference~(MILCOM)}",
	pages = "1--6",
	numpages = "6",
	month = oct,
	year = "2025",
	publisher = "IEEE",
	issn = "2155-7586",
	xdoi = "10.1109/MILCOM64451.2025.11310330"
}

@Article{ ramirez2025towards,
	author = "Alejandro Ramírez-Arroyo and O.~S.~Peñaherrera-Pulla and Preben Mogensen",
	title = "{Towards Reliable Connectivity: Measurement-Driven Assessment of Starlink and OneWeb Non-Terrestrial and 5G Terrestrial Networks}",
	journal = "{IEEE Open Journal of the Communications Society}",
	pages = "1",
	numpages = "1",
	year = "2026",
	issn = "2644-125X",
	xdoi = "10.1109/OJCOMS.2026.3682548"
}

@Article{ komodromos2026signal,
	author = "Zacharias M Komodromos and Todd E Humphreys",
	title = "{Signal Parameter Estimation and Demodulation of the OneWeb Ku-Band Downlink}",
	journal = "{NPJ Wireless Technology}",
	volume = "2",
	number = "1",
	pages = "7",
	numpages = "1",
	year = "2026",
	publisher = "Nature Publishing Group UK London",
	xdoi = "https://doi.org/10.1038/s44459-025-00013-y"
}

@InProceedings{ garcia2025detailed,
	author = "Johan Garcia and Simon Sundberg and Anna Brunström",
	title = "{A Detailed Characterization of Starlink One-Way Delay}",
	booktitle = "{Proceedings of the 2025 3rd Workshop on LEO Networking and Communication}",
	series = "{LEO-NET '25}",
	pages = "439",
	numpages = "1",
	year = "2025",
	location = "Coimbra, Portugal",
	publisher = "Association for Computing Machinery",
	address = "New York, NY, USA",
	isbn = "9798400720901",
	url = "https://doi.org/10.1145/3748749.3749090",
	xdoi = "10.1145/3748749.3749090"
}

@InProceedings{ lai2025leocc,
	author = "Zeqi Lai and Zonglun Li and Qian Wu and Hewu Li and Jihao Li and Xin Xie and Yuanjie Li and Jun Liu and Jianping Wu",
	title = "{LeoCC: Making Internet Congestion Control Robust to LEO Satellite Dynamics}",
	booktitle = "{Proceedings of the ACM SIGCOMM 2025 Conference}",
	series = "{SIGCOMM '25}",
	pages = "12946",
	numpages = "1",
	year = "2025",
	location = "S\~{a}o Francisco Convent, Coimbra, Portugal",
	publisher = "Association for Computing Machinery",
	address = "New York, NY, USA",
	isbn = "9798400715242",
	url = "https://doi.org/10.1145/3718958.3750491",
	xdoi = "10.1145/3718958.3750491"
}

@InProceedings{ ohs2025phantomlink,
	author = "Robin Ohs and Gregory F Stock and Juan A Fraire and Holger Hermanns and Andreas Schmidt",
	title = "{PhantomLink: Emulating Virtual End-to-End Links on Ground and in Orbit}",
	booktitle = "{Proceedings of the 2025 Applied Networking Research Workshop}",
	pages = "39--46",
	numpages = "8",
	year = "2025"
}

@InProceedings{ garcia2025tcp,
	author = "Johan Garcia and Simon Sundberg and Anna Brunström",
	title = "{TCP Congestion Control Performance over Starlink}",
	booktitle = "{Proceedings of the 2025 Applied Networking Research Workshop}",
	series = "{ANRW '25}",
	pages = "707",
	numpages = "1",
	year = "2025",
	location = "Madrid, Spain",
	publisher = "Association for Computing Machinery",
	address = "New York, NY, USA",
	isbn = "9798400720093",
	url = "https://doi.org/10.1145/3744200.3744760",
	xdoi = "10.1145/3744200.3744760"
}

@InProceedings{ pan2024measuring,
	author = "Jianping Pan and Jinwei Zhao and Lin Cai",
	title = "{Measuring the Satellite Links of a {LEO} Network}",
	booktitle = "{{IEEE} International Conference on Communications, {ICC} 2024, Denver, CO, USA, June 9-13, 2024}",
	pages = "4439--4444",
	numpages = "6",
	year = "2024",
	publisher = "IEEE",
	xdoi = "10.1109/ICC51166.2024.10623111"
}

@InProceedings{ netravali2015mahimahi,
	author = "Ravi Netravali and Anirudh Sivaraman and Somak Das and Ameesh Goyal and Keith Winstein and James Mickens and Hari Balakrishnan",
	title = "{Mahimahi: Accurate Record-and-Replay for HTTP}",
	booktitle = "{Proceedings of the 2015 USENIX Conference on Usenix Annual Technical Conference}",
	series = "{USENIX ATC '15}",
	pages = "417--429",
	numpages = "13",
	year = "2015",
	location = "Santa Clara, CA",
	publisher = "USENIX Association",
	address = "USA",
	isbn = "978-1-931971-225",
	url = "https://www.usenix.org/system/files/conference/atc15/atc15-paper-netravali.pdf"
}

@InProceedings{ kassem2022browser,
	author = "Mohamed~M. Kassem and Aravindh Raman and Diego Perino and Nishanth Sastry",
	title = "{A Browser-Side View of Starlink Connectivity}",
	booktitle = "{Proceedings of the 22nd ACM Internet Measurement Conference}",
	series = "{IMC '22}",
	pages = "151--158",
	numpages = "8",
	year = "2022",
	location = "Nice, France",
	publisher = "Association for Computing Machinery",
	address = "New York, NY, USA",
	isbn = "9781450392594",
	url = "https://doi.org/10.1145/3517745.3561457",
	xdoi = "10.1145/3517745.3561457"
}

@InProceedings{ ma2023network,
	author = "Sami Ma and Yi Ching Chou and Haoyuan Zhao and Long Chen and Xiaoqiang Ma and Jiangchuan Liu",
	title = "{Network Characteristics of LEO Satellite Constellations: A Starlink-Based Measurement from End Users}",
	booktitle = "{IEEE INFOCOM 2023 - IEEE Conference on Computer Communications}",
	pages = "1--10",
	numpages = "10",
	month = may,
	year = "2023",
	publisher = "IEEE",
	issn = "2641-9874",
	xdoi = "10.1109/INFOCOM53939.2023.10228912"
}

@InProceedings{ tanveer2023making,
	author = "Hammas Bin Tanveer and Mike Puchol and Rachee Singh and Antonio Bianchi and Rishab Nithyanand",
	title = "{Making Sense of Constellations: Methodologies for Understanding Starlink's Scheduling Algorithms}",
	booktitle = "{Companion of the 19th International Conference on Emerging Networking EXperiments and Technologies}",
	series = "{CoNEXT 2023}",
	pages = "373",
	numpages = "1",
	year = "2023",
	location = "Paris, France",
	publisher = "Association for Computing Machinery",
	address = "New York, NY, USA",
	isbn = "9798400704079",
	url = "https://doi.org/10.1145/3624354.3630586",
	xdoi = "10.1145/3624354.3630586"
}

@InProceedings{ garcia2023multi,
	author = "Johan Garcia and Simon Sundberg and Giuseppe Caso and Anna Brunström",
	title = "{Multi-Timescale Evaluation of Starlink Throughput}",
	booktitle = "{Proceedings of the 1st ACM Workshop on LEO Networking and Communication}",
	series = "{LEO-NET '23}",
	pages = "316",
	numpages = "1",
	year = "2023",
	location = "Madrid, Spain",
	publisher = "Association for Computing Machinery",
	address = "New York, NY, USA",
	isbn = "9798400703324",
	url = "https://doi.org/10.1145/3614204.3616108",
	xdoi = "10.1145/3614204.3616108"
}

@InProceedings{ mohan2024multifaceted,
	author = "Nitinder Mohan and Andrew~E. Ferguson and Hendrik Cech and Rohan Bose and Prakita Rayyan Renatin and Mahesh~K. Marina and J{\"o}rg Ott",
	title = "{A Multifaceted Look at Starlink Performance}",
	booktitle = "{Proceedings of the ACM Web Conference 2024}",
	series = "{WWW '24}",
	pages = "2723734",
	numpages = "1",
	year = "2024",
	location = "Singapore, Singapore",
	publisher = "Association for Computing Machinery",
	address = "New York, NY, USA",
	isbn = "9798400701719",
	url = "https://doi.org/10.1145/3589334.3645328",
	xdoi = "10.1145/3589334.3645328"
}

@InProceedings{ barbosa2023comparative,
	author = "George Barbosa and Sirapop Theeranantachai and Beichuan Zhang and Lixia Zhang",
	title = "{A Comparative Evaluation of TCP Congestion Control Schemes over Low-Earth-Orbit (LEO) Satellite Networks}",
	booktitle = "{Proceedings of the 18th Asian Internet Engineering Conference}",
	pages = "105--112",
	numpages = "8",
	year = "2023"
}

@Article{ kokkoniemi2024mission,
	author = "Heli Kokkoniemi-Tarkkanen and Kimmo Ahola and Jani Suomalainen and Marko Höyhtyä and Markus Säynevirta and Atte Kivistö",
	title = "{Mission-Critical Connectivity Over LEO Satellites: Performance Measurements Using OneWeb System}",
	journal = "{IEEE Aerospace and Electronic Systems Magazine}",
	volume = "40",
	number = "2",
	pages = "18--30",
	numpages = "13",
	year = "2025",
	publisher = "IEEE",
	xdoi = "10.1109/MAES.2024.3490538"
}

@Article{ ullah2025starlink,
	author = "Muhammad Asad Ullah and Antti Heikkinen and Mikko Uitto and Marko H{\"o}yhty{\"a} and Antti Anttonen and Konstantin Mikhaylov and Timo Lind",
	title = "{Starlink in Northern Europe: A New Look at Stationary and In-Motion Performance}",
	journal = "{arXiv Preprint arXiv:2502.15552}",
	year = "2025",
	xdoi = "10.48550/arXiv:2502.15552"
}

@Article{ laniewski2025measuring,
	author = "Dominic Laniewski and Eric Lanfer and Nils Aschenbruck",
	title = "{Measuring Mobile Starlink Performance: A Comprehensive Look}",
	journal = "{IEEE Open Journal of the Communications Society}",
	volume = "6",
	pages = "1266--1283",
	numpages = "18",
	year = "2025",
	publisher = "IEEE",
	issn = "2644-125X",
	xdoi = "10.1109/OJCOMS.2025.3539836"
}

@Article{ ma2024leo,
	author = "Sami Ma and Yi Ching Chou and Miao Zhang and Hao Fang and Haoyuan Zhao and Jiangchuan Liu and William~I. Atlas",
	title = "{LEO Satellite Network Access in the Wild: Potentials, Experiences, and Challenges}",
	journal = "{IEEE Network}",
	volume = "38",
	number = "6",
	pages = "396--403",
	numpages = "8",
	year = "2024",
	publisher = "IEEE",
	xdoi = "10.1109/MNET.2024.3391271"
}

@Article{ raman2023dissecting,
	author = "Aravindh Raman and Matteo Varvello and Hyunseok Chang and Nishanth Sastry and Yasir Zaki",
	title = "{Dissecting the Performance of Satellite Network Operators}",
	journal = "{Proc. ACM Netw.}",
	volume = "1",
	number = "CoNEXT3",
	numpages = "25",
	month = nov,
	year = "2023",
	publisher = "Association for Computing Machinery",
	address = "New York, NY, USA",
	url = "https://doi.org/10.1145/3629137",
	articleno = "15",
	issue_date = "December 2023",
	xdoi = "10.1145/3629137"
}

@InProceedings{ michel2022first,
	author = "Fran\c{c}ois Michel and Martino Trevisan and Danilo Giordano and Olivier Bonaventure",
	title = "{A First Look at Starlink Performance}",
	booktitle = "{Proceedings of the 22nd ACM Internet Measurement Conference}",
	series = "{IMC '22}",
	pages = "13036",
	numpages = "1",
	year = "2022",
	location = "Nice, France",
	publisher = "Association for Computing Machinery",
	address = "New York, NY, USA",
	isbn = "9781450392594",
	url = "https://doi.org/10.1145/3517745.3561416",
	xdoi = "10.1145/3517745.3561416"
}

@Article{ khan2023realistic,
	author = "F{\'a}tima Khan and Cristina Hervella and Luis Diez and F{\'a}tima Fern{\'a}ndez and N{\'e}stor J Hern{\'a}ndez Marcano and Rune Hylsberg Jacobsen and Ram{\'o}n Ag{\"u}ero",
	title = "{Realistic Assessment of Transport Protocols Performance over LEO-Based Communications}",
	journal = "{Computer Networks}",
	volume = "236",
	pages = "110008",
	numpages = "1",
	year = "2023",
	publisher = "Elsevier"
}

\newpage

\appendix

\section{Ethics}

This work does not raise any ethical issues.

\section{Open Science}

Upon acceptance of the paper, we will provide measurement data and emulation traces suitable for Mahimahi~\cite{netravali2015mahimahi}.

\section{Generative AI}

Claude Sonnet 4.5/5.5 and Qwen 3.8 Flash-next assisted with the implementation of data analysis scripts, adversarial review, polishing of LaTeX formatting, and language editing.

\section{Network Path}
\label{sec:traceroute}

Listing~\ref{listing:traceroute-insideout-oslo} shows the route from the first NIC port, to the OneWeb user terminal located in Oslo, onto the satellite link towards the Amsterdam Point-of-Presence, and then over the terrestrial Internet network to the second NIC port at the measurement server.

\begin{lstlisting}[
    language=sh, 
    float=*, 
    basicstyle=\small\ttfamily, 
    columns=fullflexible, 
    keepspaces=true, 
    breaklines=true, 
    % --- New Visual Settings ---
    backgroundcolor=\color{terminalbg},
    frame=single,                    % Draws a box around the code
    rulecolor=\color{terminalframe}, % Color of the frame
    framesep=8pt,                    % Padding between the text and the frame
    xleftmargin=8pt,                 % Keeps the frame aligned with document margins
    xrightmargin=8pt,
    label={listing:traceroute-insideout-oslo}, 
    caption={Traceroute from OneWeb terminal at Oslo Metropolitan University roof in Oslo to a public IP address network at OsloMet/SimulaMet.}]
sudo traceroute -i oneweb -N 1 -t 2 -T -O ecn 185.196.88.73
traceroute to 185.196.88.73 (185.196.88.73), 30 hops max, 44 byte packets
 1  ui.oneweb.systems (192.168.100.1)  3.923 ms  4.365 ms  3.937 ms
 2  * * *
 3  ip-10-83-76-177.eu-west-2.compute.internal (10.83.76.177)  99.406 ms  99.648 ms  98.923 ms
 4  ip-10-201-1-125.eu-west-2.compute.internal (10.201.1.125)  99.945 ms  99.651 ms  98.931 ms
 5  ip-10-201-1-124.eu-west-2.compute.internal (10.201.1.124)  100.920 ms  98.665 ms  98.926 ms
 6  ip-10-201-1-137.eu-west-2.compute.internal (10.201.1.137)  99.947 ms  98.688 ms  99.940 ms
# AS1821, Infosat Communications LP, Network Innovations
 7  162.251.77.1 (162.251.77.1)  98.956 ms  100.600 ms  98.900 ms
# Entering AS47973, Digital Reality, Amsterdam
 8  51.163.166.233 (51.163.166.233)  100.923 ms  101.086 ms  97.899 ms
# Entering AS1299, Arelion
 9  adm-b3-link.ip.twelve99.net (213.248.88.97)  100.942 ms  100.711 ms  98.940 ms
10  adm-bb1-link.ip.twelve99.net (62.115.142.236)  101.929 ms adm-bb1-link.ip.twelve99.net (62.115.136.220)  100.253 ms adm-bb1-link.ip.twelve99.net (62.115.142.236)  99.295 ms
11  hbg-bb3-link.ip.twelve99.net (80.91.252.43)  107.229 ms *  106.118 ms
12  oso-b1-link.ip.twelve99.net (62.115.112.85)  117.914 ms  117.726 ms  118.940 ms
13  nexthop-ic-380289.ip.twelve99-cust.net (62.115.154.125)  116.920 ms  118.810 ms  116.927 ms
# Entering AS49788, NextHop, Oslo
14  ae2.2312.b01-jbt1-osl-no.nexthop.no (91.218.184.233)  118.923 ms  119.191 ms  116.928 ms
15  45.153.104.15 (45.153.104.15)  118.935 ms  117.127 ms  118.902 ms
# Entering AS16065 (SimulaMet)
16  * * *
17  * * *

 
\end{lstlisting}

\section{Throughput and Delay Distributions}
\label{sec:AppendixDistro}

\begin{figure}[h]
    \centering
        \includegraphics[height=3.90cm]{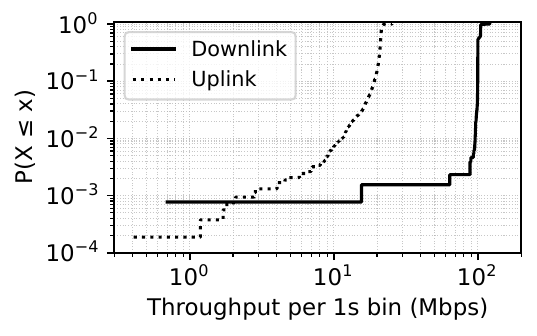}
        \includegraphics[height=3.90cm]{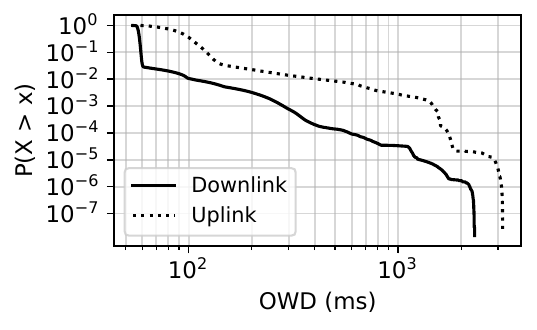}
    \caption{Overall distribution of Throughput and OWD} 
    \label{fig:2602_DLUL_CECDF}
\end{figure}

This study focuses mainly on the structural aspects of throughput and delay, but we here also provide distributional properties for these. Figure~\ref{fig:2602_DLUL_CECDF} shows the empirical cumulative distribution function~(ECDF) for the throughput computed over 1~s bins, only considering bins with traffic during the whole bin time. Also provided is the complementary ECDF of the OWD for all below-capacity probe packets.
Note the logarithmic axes which allows a clearer view of distribution tail behavior.  As relates to the relatively high fraction of UL OWD measurements with high OWDs of 200+~ms, this is mainly a result of under-capacity runs such as the one seen in Figure~\ref{fig:IMC26_LOSS_4}. Each of the four such runs produces a large number of observations with high UL OWD values.

\section{Queue-size fitting}
\label{sec:AppendixQfitting}

\begin{figure}[h]
    \centering
        \includegraphics[width=0.69\columnwidth]{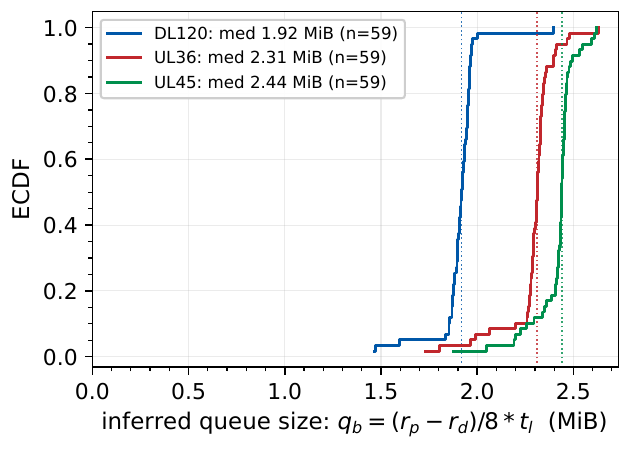}
    \caption{CDF of DL and UL inferred queue sizes} 
    \label{fig:2602_DLUL_Q_fit}
\end{figure}

Figure~\ref{fig:2602_DLUL_Q_fit} shows the distribution of inferred queue sizes across the 59 runs of the above-capacity probe rates of 120~Mbps for DL, and 36 and 45~Mbps for UL. The queue size estimations are generally consistent across runs, but with some tail outliers. 

\section{Send vs.\ Receive Time Intuition}
\label{sec:AppendixSvsR}

\begin{figure*}[b]
    \centering
    \subfigure[Throughput 5~s, 1~s bin size]{
        \label{subfig:IMC26_260210_UL_TPUT_Z0-APP}
        \includegraphics[height=2.6cm]{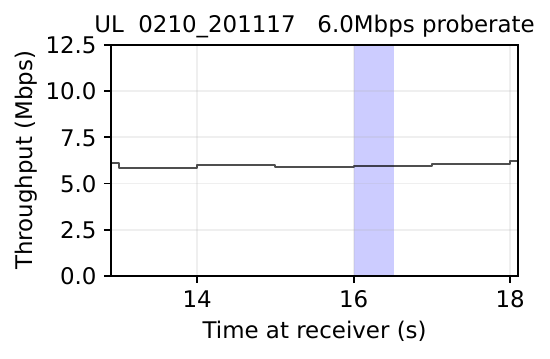}
    }%
    \hfill
    \subfigure[Throughput 500~ms, 50~ms bin size]{
        \label{subfig:IMC26_260210_UL_TPUT_Z1-APP_}
        \includegraphics[height=2.6cm]{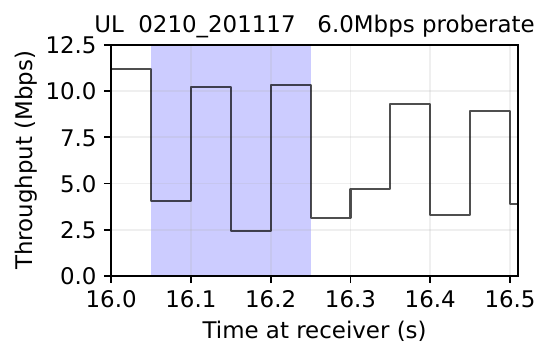}
    }
    \subfigure[Send vs.\ Receive time, 200~ms]{
        \label{subfig:IMC26_260210_UL_SNDRCV}
        \includegraphics[height=2.55cm]{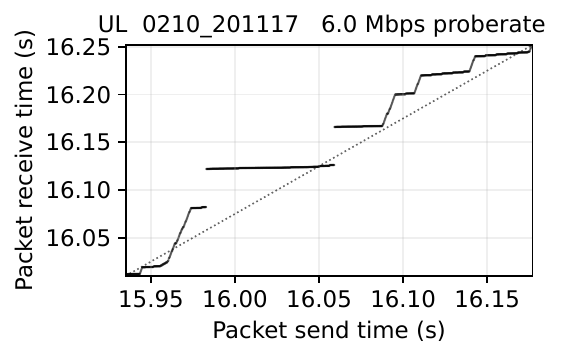}
    }%
    \hfill
    \subfigure[OWD 200~ms, same as Figure~\ref{subfig:IMC26_260210_UL_OWD_Z2} ]{
        \label{subfig:IMC26_260210_UL_OWD_APP}
        \includegraphics[height=2.55cm]{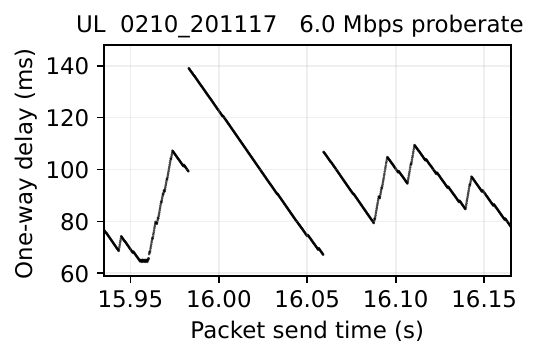}
    }
    \caption{Same UL data from multiple viewpoints. Note that subfigures a and b have packet receive time on x-axis, while c and d have packet send time on x-axis.} 
    \label{fig:2602_SndRcvIntuition}
\end{figure*}

To illustrate the coupling between throughput, scheduling and delay, as well as the packet send versus receive time references,
Figure~\ref{fig:2602_SndRcvIntuition} 
provides graphs of the same time region but from multiple viewpoints.

\section{Graphs for Additional Example Runs}
\label{sec:AppendixGraphs}

\begin{figure*}[b]
    \centering
    \subfigure[DL 200~s view, 1~s bin size]{
        \label{subfig:2602_DL_TPUT_Z0_PAIR_APP}
        \begin{minipage}{0.495\columnwidth}
            \centering
            \includegraphics[width=\linewidth]{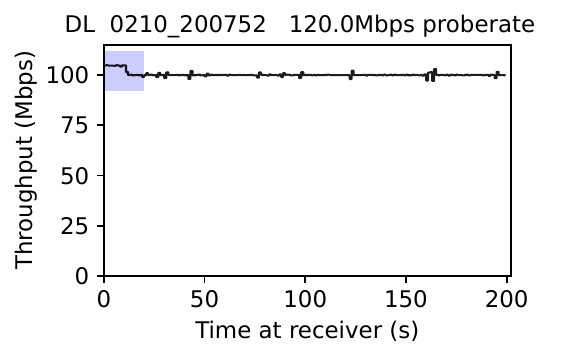}\\[0.5ex]
            \includegraphics[width=\linewidth]{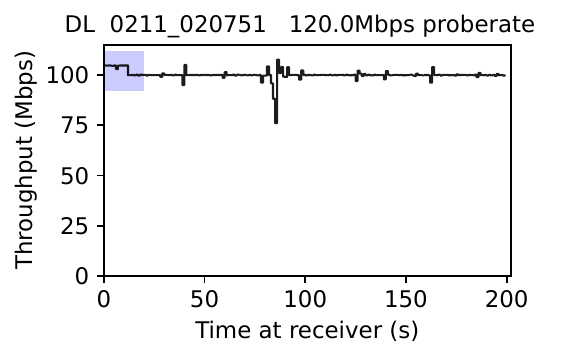}
        \end{minipage}
    }%
    \subfigure[DL 20~s view, 100~ms bin size]{
        \label{subfig:2602_DL_TPUT_Z1_PAIR_APP}
        \begin{minipage}{0.47\columnwidth}
            \centering
            \includegraphics[width=\linewidth]{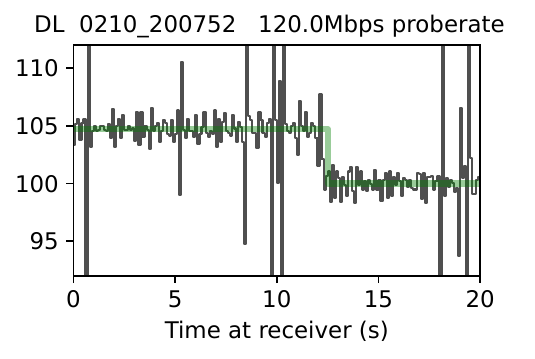}\\[0.5ex]
            \includegraphics[width=\linewidth]{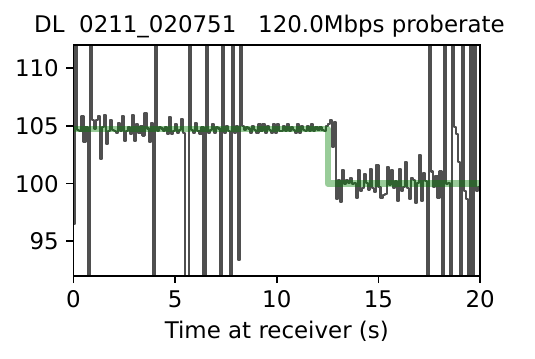}
        \end{minipage}
    }
    \subfigure[UL 200~s view, 1~s bin size]{
        \label{subfig:IMC26_260210_UL_TPUT_Z0_PAIR_36}
        \begin{minipage}{0.495\columnwidth}
            \centering
            \includegraphics[width=\linewidth]{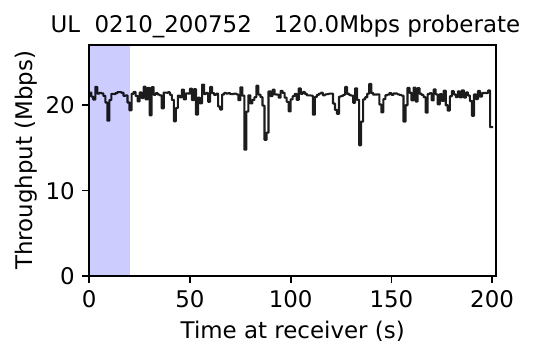}\\[0.5ex]
            \includegraphics[width=\linewidth]{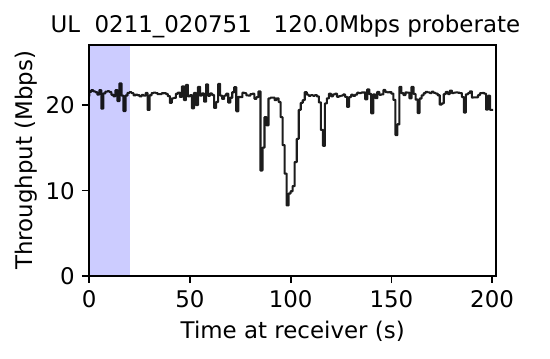}
        \end{minipage}
    }%
    \subfigure[UL 20~s view, 100~ms bin size]{
        \label{subfig:IMC26_260210_UL_TPUT_Z1_PAIR_36}
        \begin{minipage}{0.47\columnwidth}
            \centering
            \includegraphics[width=\linewidth]{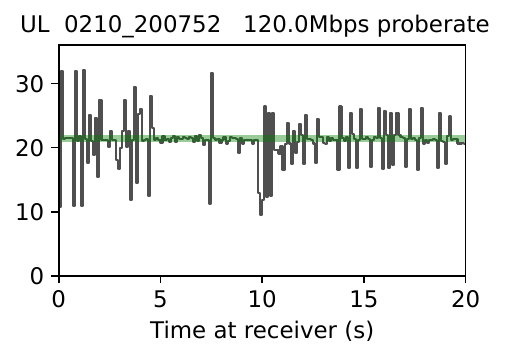}\\[0.5ex]
            \includegraphics[width=\linewidth]{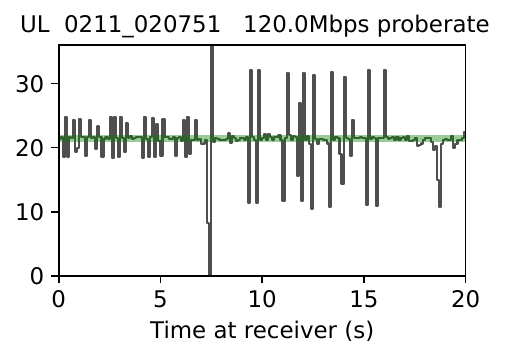}
        \end{minipage}
    }
    \caption{Throughput, 2 additional example runs}
    \label{fig:2602_TPUT_ALL_APP}
\end{figure*}

To provide more intuition on the between-run variability of our measurements, we here provide graphs for two more example runs for the aspects throughput, OWD, and queuing configuration. 
The throughput runs shown in Figure~\ref{fig:2602_TPUT_ALL_APP} are consistent with the discussions in Section~\ref{sec:Throughput}, and the 20 s subfigures exhibit good matching to the green fit lines.
The OWD runs shown in Figure~\ref{fig:2602_DLUL_OWD_ALL_APP} are consistent with the discussions in Section~\ref{sec:OWD},
In Figure~\ref{subfig:IMC26_260210_DL_OWD_Z2_PAIR} the variations in slot allocations can be seen as varying relative width between the upper and lower parts. In Figure~\ref{subfig:IMC26_260210_UL_OWD_Z3_PAIR} the upwards slopes have uniform slope coefficients, consistent with a fixed base-rate draining.

\newcommand{\figw}{0.40}
\newcommand{\fgw}{0.23}

\begin{figure*}[htbp]
    \centering
    
    \subfigure[DL 200~s view]{
        \label{subfig:IMC26_260210_DL_OWD_Z0_PAIR}
        \begin{minipage}{0.245\linewidth}
            \centering
            \includegraphics[width=\linewidth]{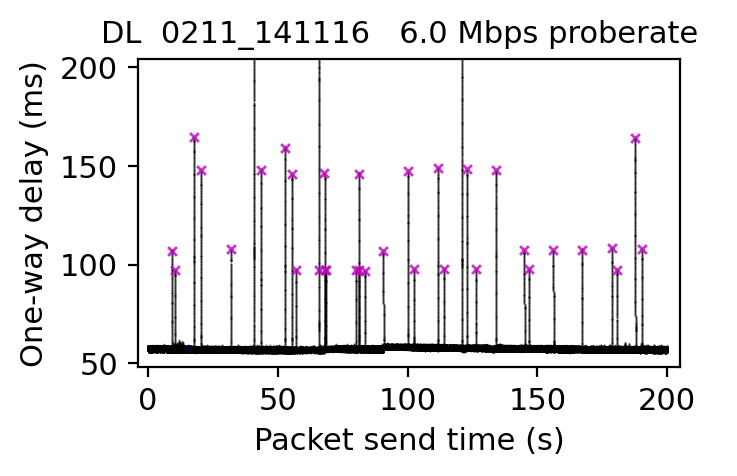}\\[0.5ex]
            \includegraphics[width=\linewidth]{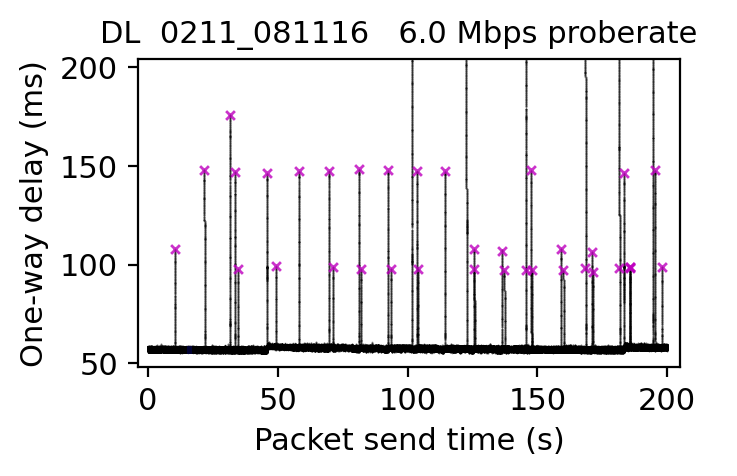}
        \end{minipage}
    }%
    \hfill
    \subfigure[DL 2~s view]{
        \label{subfig:IMC26_260210_DL_OWD_Z1_PAIR}
        \begin{minipage}{\fgw\linewidth}
            \centering
            \includegraphics[width=\linewidth]{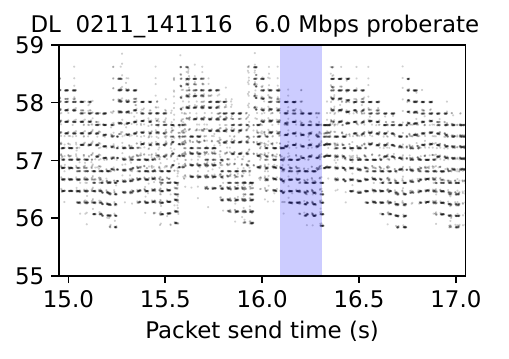}\\[0.5ex]
            \includegraphics[width=\linewidth]{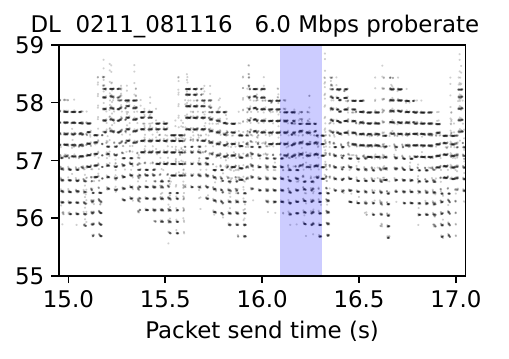}
        \end{minipage}
    }%
    \hfill
    \subfigure[DL 200~ms view]{
        \label{subfig:IMC26_260210_DL_OWD_Z2_PAIR}
        \begin{minipage}{\fgw\linewidth}
            \centering
            \includegraphics[width=\linewidth]{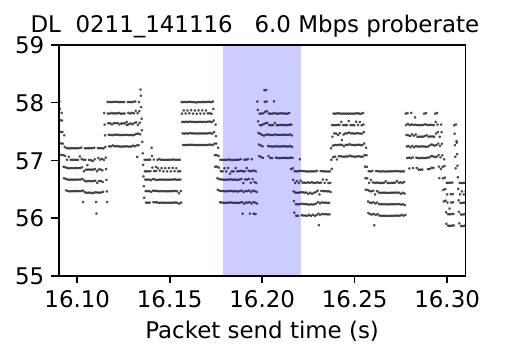}\\[0.5ex]
            \includegraphics[width=\linewidth]{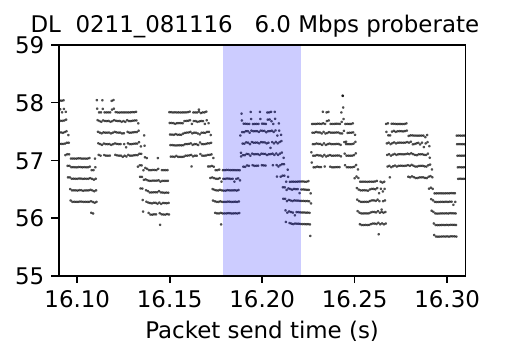}
        \end{minipage}
    }%
    \hfill
    \subfigure[DL 40~ms view]{
        \label{subfig:IMC26_260210_DL_OWD_Z3_PAIR}
        \begin{minipage}{\fgw\linewidth}
            \centering
            \includegraphics[width=\linewidth]{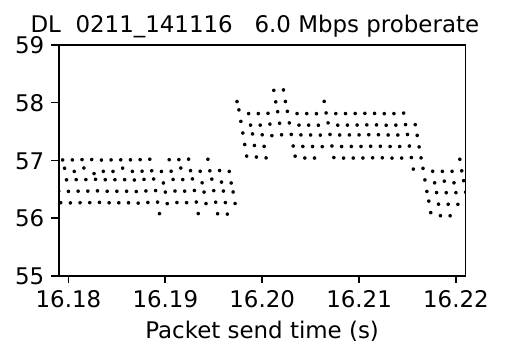}\\[0.5ex]
            \includegraphics[width=\linewidth]{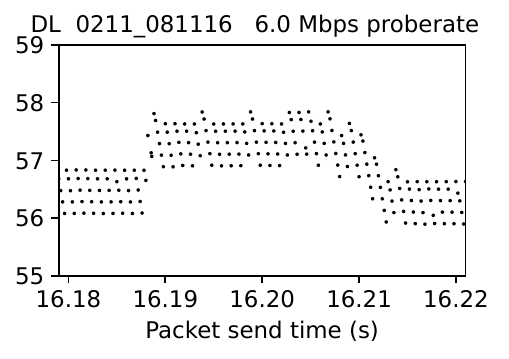}
        \end{minipage}
    }    
    \subfigure[UL 200~s view]{
        \label{subfig:IMC26_260210_UL_OWD_Z0_PAIR}
        \begin{minipage}{0.245\linewidth}
            \centering
            \includegraphics[width=\linewidth]{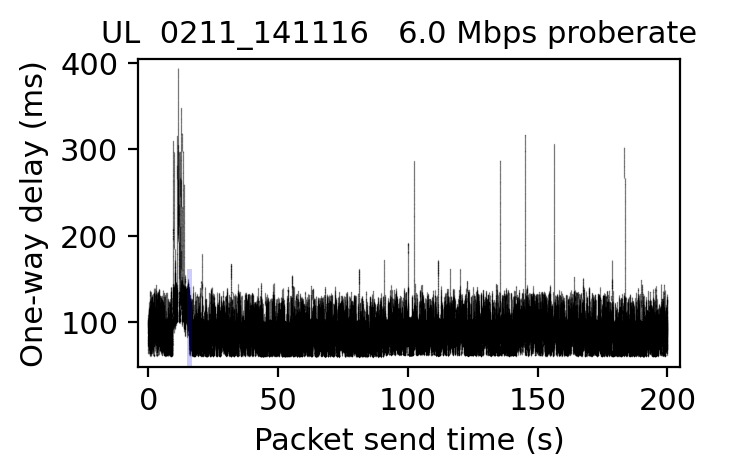}\\[0.5ex]
            \includegraphics[width=\linewidth]{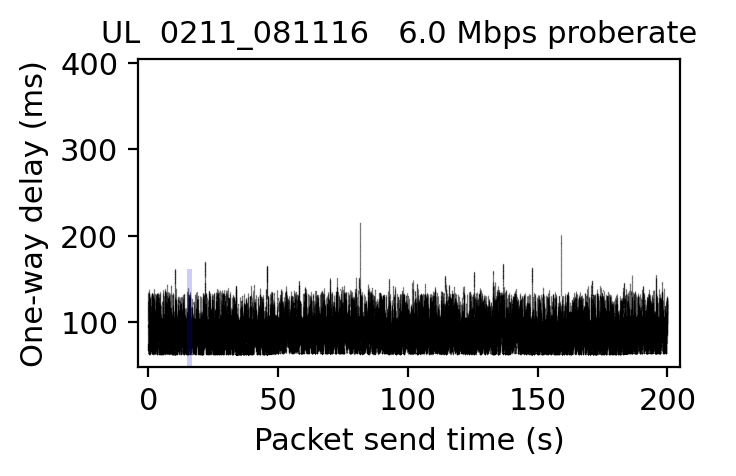}
        \end{minipage}
    }%
    \hfill
    \subfigure[UL 2~s view]{
        \label{subfig:IMC26_260210_UL_OWD_Z1_PAIR}
        \begin{minipage}{\fgw\linewidth}
            \centering
            \includegraphics[width=\linewidth]{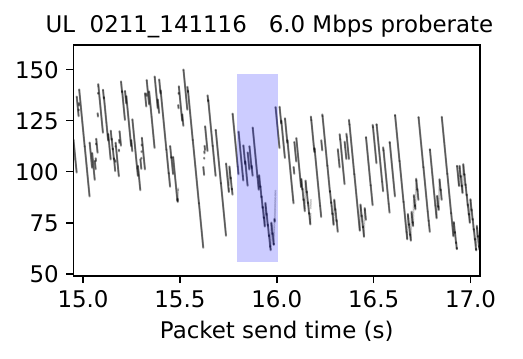}\\[0.5ex]
            \includegraphics[width=\linewidth]{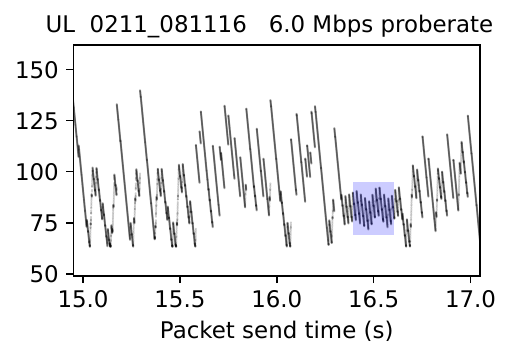}
        \end{minipage}
    }%
    \hfill
    \subfigure[UL 200~ms view]{
        \label{subfig:IMC26_260210_UL_OWD_Z2_PAIR}
        \begin{minipage}{\fgw\linewidth}
            \centering
            \includegraphics[width=\linewidth]{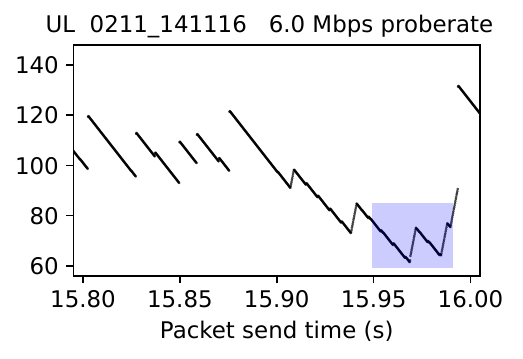}\\[0.5ex]
            \includegraphics[width=\linewidth]{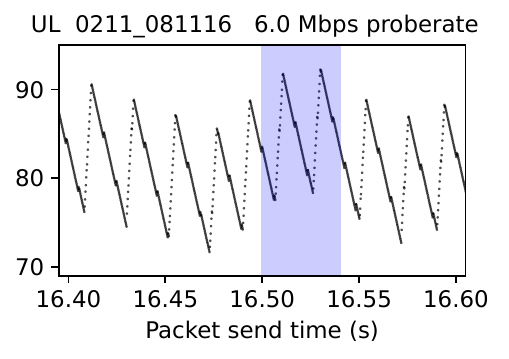}
        \end{minipage}
    }%
    \hfill
    \subfigure[UL 40~ms view]{
        \label{subfig:IMC26_260210_UL_OWD_Z3_PAIR}
        \begin{minipage}{\fgw\linewidth}
            \centering
            \includegraphics[width=\linewidth]{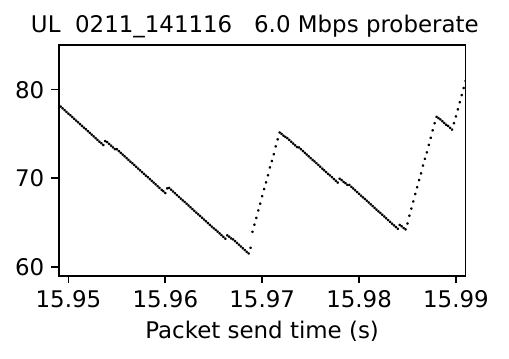}\\[0.5ex]
            \includegraphics[width=\linewidth]{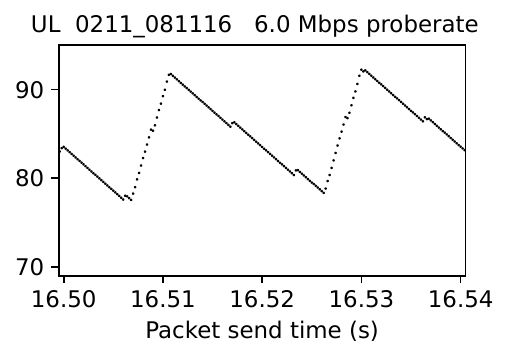}
        \end{minipage}
    }

    \caption{One-way delay, 2 additional example runs} 
    \label{fig:2602_DLUL_OWD_ALL_APP}
\end{figure*}

\begin{figure*}[htbp]
    \centering    
    \subfigure[DL 20~s view]{
        \label{subfig:IMC26_260210_DL_Q_Z0_PAIR}
        \begin{minipage}{0.246\linewidth}
            \centering
            \includegraphics[width=\linewidth]{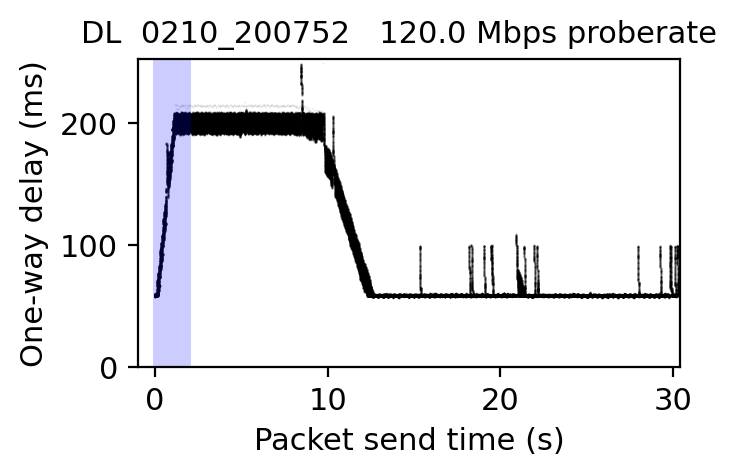}\\[0.5ex]
            \includegraphics[width=\linewidth]{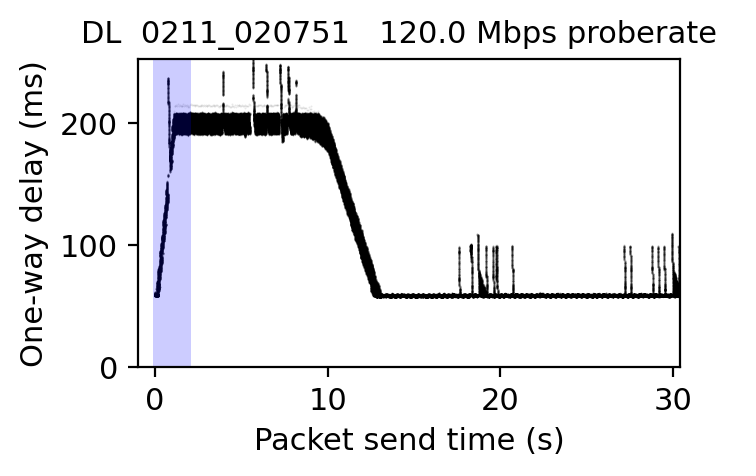}
        \end{minipage}
    }%
    \subfigure[DL 2~s view]{
        \label{subfig:IMC26_260210_DL_Q_Z1_PAIR}
        \begin{minipage}{0.23\linewidth}
            \centering
            \includegraphics[width=\linewidth]{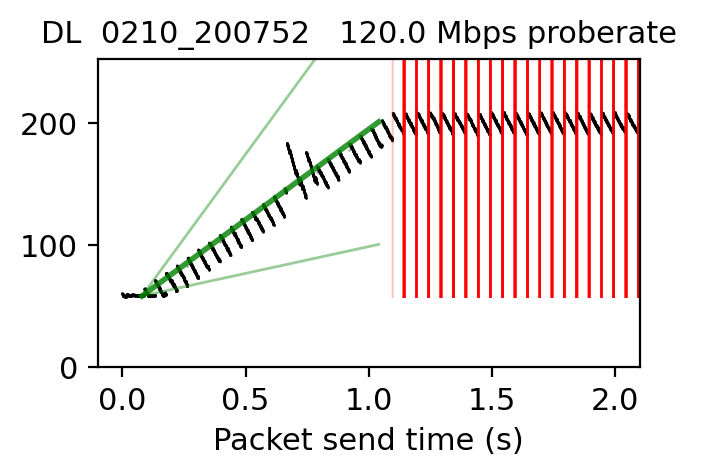}\\[0.5ex]
            \includegraphics[width=\linewidth]{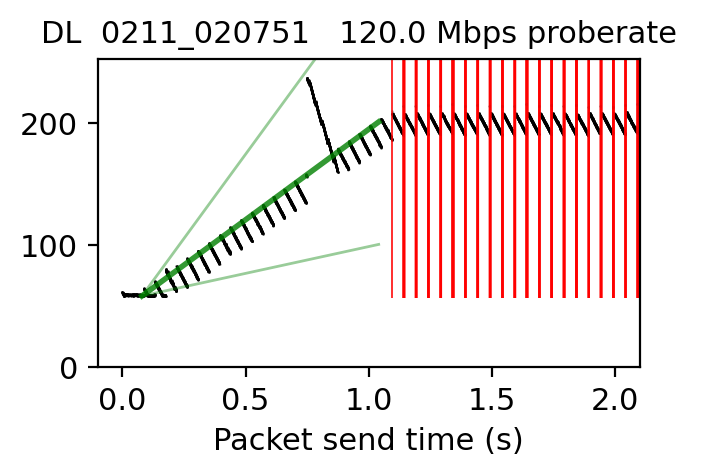}
        \end{minipage}
    }
    \subfigure[UL 20~s view]{
        \label{subfig:IMC26_260210_UL_Q_Z0_PAIR}
        \begin{minipage}{0.246\linewidth}
            \centering
            \includegraphics[width=\linewidth]{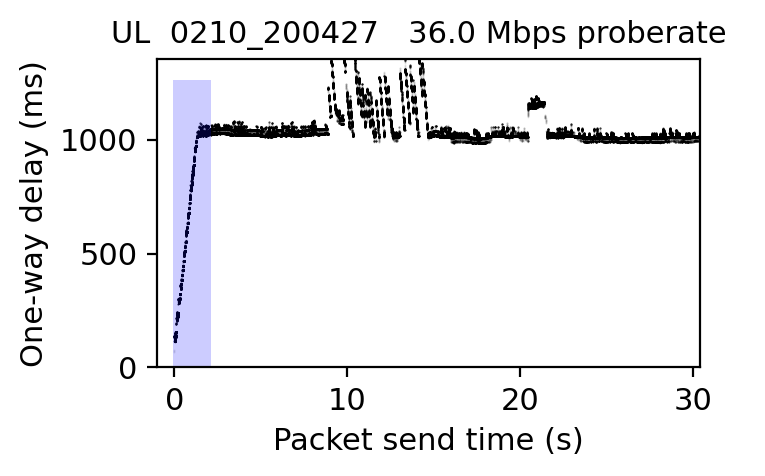}\\[0.5ex]
            \includegraphics[width=\linewidth]{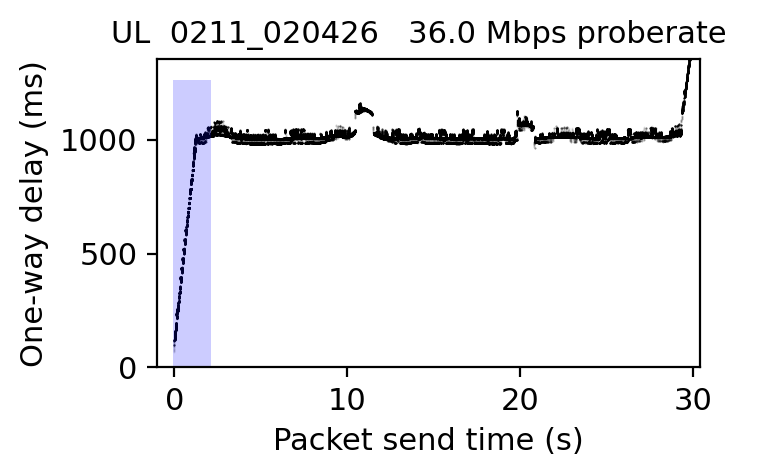}
        \end{minipage}
    }%
    \subfigure[UL 2~s view]{
        \label{subfig:IMC26_260210_UL_Q_Z1_PAIR}
        \begin{minipage}{0.23\linewidth}
            \centering
            \includegraphics[width=\linewidth]{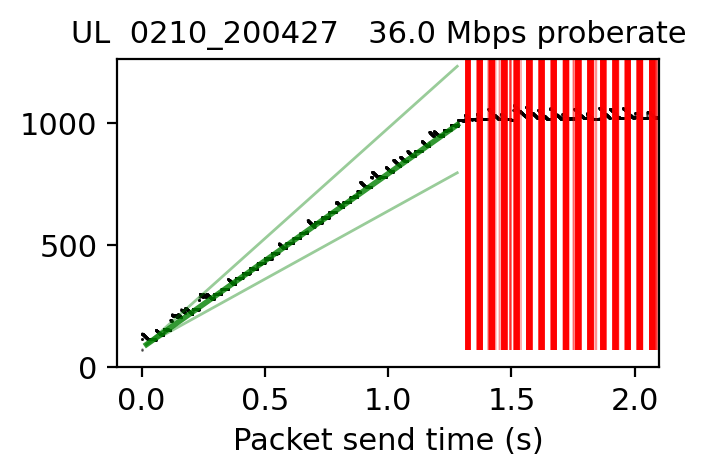}\\[0.5ex]
            \includegraphics[width=\linewidth]{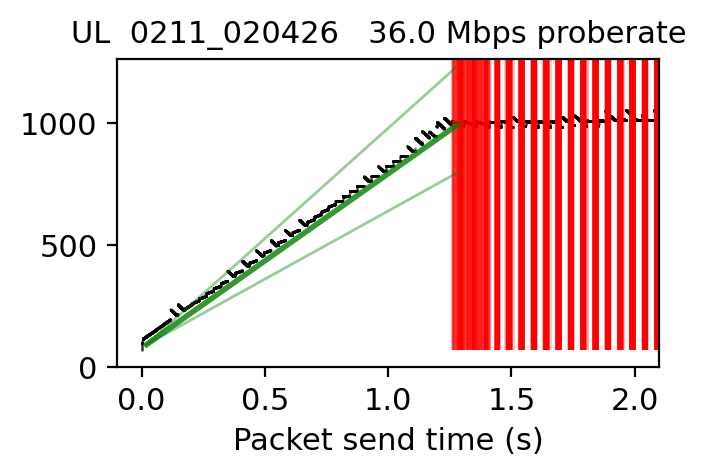}
        \end{minipage}
    }
    \caption{Queuing dynamics, 2 additional example runs} 
    \label{fig:2602_DL_Q_ALL_APP}
\end{figure*}

\end{document}